\documentclass[aps,pre,reprint,superscriptaddress,longbibliography,nofootinbib]{revtex4-2}

\usepackage{amsmath,amssymb}
\usepackage{graphicx}
\usepackage{booktabs}
\usepackage{xcolor}
\usepackage[hidelinks]{hyperref}
\def\be{\begin{equation}}
\def\ee{\end{equation}}
\newcommand{\Rup}{\mathcal{R}_{\rm Rup}}
\newcommand{\Li}{\mathrm{Li}}

\begin{document}

\title{Geometrothermodynamics of Intermediate Quantum Statistics}

\author{Sasha A. Zaldivar}
\email{sasha@ciencias.unam.mx}
\affiliation{Instituto de Ciencias Nucleares, Universidad Nacional Aut\'onoma de M\'exico, AP 70543, Mexico City, Mexico}

\author{Anuar Idrissov}
\email{anuar.idrissov@gmail.com}
\affiliation{Instituto de Ciencias Nucleares, Universidad Nacional Aut\'onoma de M\'exico, AP 70543, Mexico City, Mexico}
\affiliation{Fesenkov Astrophysical Institute, Observatory 23, 050020, Almaty, Kazakhstan}
\affiliation{Al-Farabi Kazakh National University, Al-Farabi av. 71, 050040, Almaty, Kazakhstan}

\author{Hernando Quevedo}
\email{quevedo@nucleares.unam.mx}
\affiliation{Instituto de Ciencias Nucleares, Universidad Nacional Aut\'onoma de M\'exico, AP 70543, Mexico City, Mexico}
\affiliation{Dipartimento di Fisica and ICRA, Universit\`a di Roma ``La Sapienza'', Roma, Italy}
\affiliation{Al-Farabi Kazakh National University, Al-Farabi av. 71, 050040, Almaty, Kazakhstan}

\begin{abstract}
We study ideal gases obeying Haldane--Wu, Gentile, and Polychronakos statistics by means of geometrothermodynamics (GTD), a Legendre-invariant geometric description of thermodynamics. We show that a single response function governs the singularity conditions of the GTD metrics and the Ruppeiner curvature. In three dimensions the GTD metrics share a curvature singularity at Bose--Einstein condensation, which is absent if the occupation of a state is bounded. In the dilute limit the Ruppeiner curvature is proportional to the second virial coefficient, and Gentile gases in which a state can hold two or more particles behave as bosons, although they never condense. Interestingly, a Polychronakos gas is exactly equivalent to a Bose or Fermi gas with a rescaled energy and an additional constant entropy per particle. This constant does not affect the Ruppeiner geometry, but it modifies the GTD metrics, and two of their curvatures diverge faster at condensation.
\end{abstract}

\maketitle
\section{Introduction}
\label{sec:introduction}

Quantum statistics is one of the fundamental ingredients in the description of many-particle systems. In three spatial dimensions, the standard quantum gases are described by Bose--Einstein and Fermi--Dirac statistics, which differ essentially in the allowed occupation of one-particle states. Nevertheless, several generalizations of the conventional quantum-statistical framework have shown that intermediate forms of statistics can be consistently formulated and can lead to thermodynamic properties that interpolate, in different senses, between bosonic and fermionic behavior. Such generalizations are relevant not only as formal extensions of statistical mechanics but also as effective descriptions of systems in which exclusion, state counting, or dimensionality modifies the usual quantum-statistical structure.

An early proposal of intermediate statistics was introduced by Gentile, who replaced the unrestricted bosonic occupation of a one-particle state by a finite maximum occupation number \cite{Gentile1940,Gentile1942}. In this formulation, Bose--Einstein statistics is recovered when the maximum occupation number becomes unbounded, whereas Fermi--Dirac statistics corresponds to the case in which no more than one particle can occupy a given state, in accordance with the Pauli exclusion principle. Gentile statistics therefore provides a particularly direct modification of the occupation rule and has remained a useful model for investigating thermodynamic systems with restricted state occupancy.

A conceptually different generalization was introduced by Haldane in terms of fractional exclusion statistics \cite{Haldane1991}. Instead of modifying only the maximum occupation of a state, Haldane characterized statistics through the change in the dimension of the available one-particle Hilbert space as particles are added to the system. Wu subsequently derived the statistical distribution of an ideal gas obeying this generalized exclusion principle \cite{Wu1994}. The resulting Haldane--Wu statistics continuously connects the Bose and Fermi limits through an exclusion parameter and has provided a useful framework for the thermodynamics of systems with generalized state counting. Closely related developments include applications to anyonic systems and generalized exclusion-statistics models \cite{Mirza2008,Mirza2009}.\footnote{For anyons in general see Refs.~\cite{LeinaasMyrheim1977,Wilczek1982,Arovas1985,Khare2005}.} The thermodynamics of the ideal exclusion gas was worked out in Refs.~\cite{Isakov1994,NayakWilczek1994}, its second virial coefficient was obtained in Ref.~\cite{MurthyShankar1994}, anyons in the lowest Landau level were shown to obey this statistics \cite{DasnieresOuvry1994}, and a combinatorial interpretation of the Haldane--Wu state counting was given in Ref.~\cite{AringazinMazhitov2002}.

Another realization of generalized exclusion statistics was proposed by Polychronakos \cite{Polychronakos1996}. Although it is related to the general idea of exclusion statistics, its occupation law differs from the Haldane--Wu distribution and leads to a distinct interpolation among statistical regimes. Polychronakos formulated statistics in terms of a priori occupation probabilities of a single level. The simplest nontrivial choice defines $\alpha$-statistics, with mean occupation $\bar n=1/(e^{\beta(\varepsilon-\mu)}+\alpha)$ and $-1\le\alpha\le1$, and this is the model that we study here.\footnote{Recently, a different continuation of exclusion statistics to negative exclusion parameter, known as inclusion statistics, was also proposed \cite{OuvryPolychronakos2023}, and its Ruppeiner geometry has just been analyzed \cite{Ardabili2026}.} The thermodynamic properties of Haldane--Wu, Gentile, and Polychronakos gases should therefore not be regarded as different parametrizations of a single model. They represent different prescriptions for implementing intermediate or generalized statistics, and their comparison provides a natural setting in which to identify properties that depend on the particular statistical construction and properties that have a more universal thermodynamic character.
A comparative analysis of different interpolations between Bose and Fermi statistics, including their partition functions and state-counting properties, was presented in Ref.~\cite{Chaturvedi1997}.

A geometric description offers an additional way of investigating this question. The use of differential geometry in equilibrium thermodynamics was developed in the Hessian formulations of Weinhold and Ruppeiner \cite{Weinhold1975,Ruppeiner1979,Ruppeiner1995}. In particular, the Ruppeiner metric is closely related to thermodynamic fluctuation theory, and its scalar curvature has been extensively used to characterize thermodynamic interaction and critical behavior \cite{Ruppeiner2010}. The geometry of ideal quantum gases is nontrivial because quantum statistics itself produces effective correlations even in the absence of an ordinary interaction potential. This observation has motivated several applications of thermodynamic geometry to quantum gases and generalized statistics \cite{JanyszekMrugala1990}.

Gentile statistics was investigated geometrically by Oshima, Obata, and Hara, who analyzed the scalar curvature of ideal quantum gases with a finite maximum occupation number \cite{Oshima1999}. The Ruppeiner geometry of anyon gases was subsequently studied both perturbatively and nonperturbatively \cite{Mirza2008,Mirza2009}. A systematic thermodynamic-geometric treatment of fractional statistics was presented by Mirza and Mohammadzadeh \cite{Mirza2010}, including Haldane--Wu, Gentile, and Polychronakos statistics. These studies showed that thermodynamic curvature contains detailed information about the statistical parameter, the interpolation between bosonic and fermionic behavior, and, where applicable, condensation phenomena. They also provide an important reference against which alternative geometric formulations can be compared.

Hessian thermodynamic metrics, however, depend on the thermodynamic potential used to construct them. This is relevant because ordinary equilibrium thermodynamics is invariant under Legendre transformations, whereas the Hessian form of a metric is not in general preserved under a change of thermodynamic potential. Geometrothermodynamics (GTD) was introduced to formulate equilibrium thermodynamics geometrically while incorporating Legendre invariance as a fundamental requirement \cite{Quevedo2007,Quevedo2008}. In GTD, the thermodynamic phase space is endowed with a contact structure and a Legendre-invariant metric, while the equilibrium space is obtained by a pullback determined by the fundamental equation. The resulting metrics can then be used to investigate thermodynamic interaction, stability, and critical behavior without selecting a preferred thermodynamic potential \cite{Alvarez2008,VazquezQuevedoSanchez2010,QuevedoSanchezTajVazquez2011,Bravetti2013,PinedaReyes2019,Pineda2019}.

The role of homogeneity and generalized homogeneity is particularly important in this construction. The fundamental equation determines not only the equilibrium manifold but also the scaling properties of the thermodynamic variables. For quasihomogeneous systems, the corresponding coefficients enter the generalized Euler identity and the induced GTD metrics \cite{QuevedoQuevedoSanchez2017,QuevedoQuevedoSanchez2019,QuevedoQuevedo2023,QuevedoQuevedo2026,Quevedo2026}. Consequently, the scaling properties of a statistical model must be established before its geometric description is constructed. This point becomes especially relevant for quantum gases, where the fundamental relation can naturally arise in parametric form and where the statistics parameter can be regarded as fixed rather than as an additional thermodynamic variable.

GTD has been applied mainly to black holes \cite{QuevedoSanchez2008,Ladino2024,Ladino2025,Ladino2026,LadinoIdrissov2026,QuevedoReview2026,Sekhmani2025}, including its relation to thermodynamic topology \cite{IdrissovQuevedo2026}, but also to ordinary thermodynamic systems \cite{Bravetti2014,QuevedoQuevedoSanchez2022}. Ideal Bose and Fermi gases have already been analyzed within GTD \cite{ZaldivarQuevedo2023}. The corresponding equilibrium geometry is nontrivial even though the particles do not interact through a conventional classical potential. The geometric structure can therefore be interpreted as reflecting the effective thermodynamic interaction generated by quantum statistics. The Bose--Einstein condensation limit also provides a particularly useful test of the geometric formalism because it allows the behavior of the GTD  metrics and their curvature to be compared with a well-defined thermodynamic critical phenomenon.

The purpose of the present work is to extend this analysis systematically to intermediate quantum statistics. We consider separately Haldane--Wu, Gentile, and Polychronakos statistics. For each model, we first derive the thermodynamic relations required to construct the fundamental equation, paying particular attention to exact closed or parametric representations. We then determine the quasihomogeneous structure and verify the corresponding generalized Euler identity. On this basis, we construct the three Legendre-invariant GTD metrics and investigate their associated singularity conditions and scalar curvatures.

An important objective is to distinguish different geometric statements that are sometimes implicitly identified. In particular, a zero of a singularity condition, a degeneration of a thermodynamic metric, and a curvature singularity are mathematically different properties and need not occur simultaneously. Their relation must therefore be established separately for each statistical model. This distinction is especially important in the analysis of condensation and other limiting thermodynamic configurations.

For each of the three statistics, the GTD analysis is followed by a comparison with thermodynamic geometry. This organization allows us to use the previously known Ruppeiner results as an independent reference while keeping the Legendre-invariant formulation as the central geometric framework. The comparison is intended to determine which conclusions depend on the choice of thermodynamic metric and which features can be associated directly with the underlying equilibrium thermodynamics. Particular attention is paid to the curvature sign, curvature singularities,  the Bose and Fermi limits, and the occurrence of condensation.

As we will see, the three statistics can be treated on the same footing, because the determinants of the metrics, the thermodynamic equilibrium conditions, and the Ruppeiner curvature are all controlled by a single response function, which is related to the isothermal compressibility of the gas. In three spatial dimensions the singularity conditions of the three GTD metrics, once their compatibility is taken into account, are satisfied together at Bose--Einstein condensation and nowhere else in the normal phase. If the occupation of a state is bounded, the gas does not condense and this singularity is absent. Polychronakos gases with $-1<\alpha<0$ do condense, but the curvatures of two of the GTD metrics then diverge faster than for the Bose gas, because the chemical potential does not vanish at condensation. We will also see that the three statistics behave differently in the dilute limit, where the Ruppeiner curvature is proportional to the second virial coefficient. While Haldane--Wu and Polychronakos statistics interpolate linearly between bosons and fermions in this limit, Gentile statistics does not interpolate at all.

The paper is organized as follows. In Sec.~\ref{sec:gtd} we summarize the GTD formalism needed for quantum statistical systems, including the fundamental equation, quasihomogeneity, the generalized Euler identity, the Legendre-invariant metrics, and the singularity conditions. In Secs.~\ref{sec:haldane-wu}, \ref{sec:gentile}, and \ref{sec:polychronakos} we study Haldane--Wu, Gentile, and Polychronakos statistics, respectively. We analyze each case first within GTD and then compare it with thermodynamic geometry. In Sec.~\ref{sec:discussion} we compare and interpret the main results, and in Sec.~\ref{sec:conclusions} we present our conclusions.

\section{Geometrothermodynamics of quantum statistical systems}
\label{sec:gtd}

\subsection{Fundamental equation and Euler identity}
\label{subsec:fundamental}

We consider $N$ particles with dispersion relation $\varepsilon=p^2/2m$ in a $d$-dimensional box of fixed volume $V$, and we set $k_B=1$. Throughout this work we consider only ideal gases. The natural thermodynamic potential for these systems is the grand potential. However, in order to compare our results directly with other geometric approaches to thermodynamics, we use the entropy and the internal energy instead. For the three statistics studied here the mean occupation $\bar n$ of a single-particle level depends only on $\beta(\varepsilon-\mu)$. Therefore, all thermodynamic quantities can be obtained from the functions
\be
f_\nu(\beta\mu)=\frac{1}{\Gamma(\nu)}\int_0^\infty d\eta\,\eta^{\nu-1}\,\bar n(\eta-\beta\mu),
\label{eq:fnu}
\ee
through the standard relations
\begin{gather}
n\lambda_T^d=f_{d/2},\quad U=\frac d2\,NT\,\frac{f_{d/2+1}}{f_{d/2}},\quad PV=\frac2d\,U,\nonumber\\
S=N\Big[\Big(1+\frac d2\Big)\frac{f_{d/2+1}}{f_{d/2}}-\beta\mu\Big],
\label{eq:thermo}
\end{gather}
where $n=N/V$ and $\lambda_T=(2\pi\hbar^2/mT)^{1/2}$. Since $\bar n$ depends only on $\beta(\varepsilon-\mu)$, we can integrate by parts to obtain
\be
\frac{\partial f_\nu}{\partial(\beta\mu)}=f_{\nu-1},
\label{eq:recursion}
\ee
which also defines $f_\nu$ for $\nu\le0$. We measure the degeneracy of the gas by $y\equiv n\lambda_T^d=f_{d/2}$. For bosons the sum over the occupations of a level is a geometric series, which converges only for $\mu<0$, i.e.\ for a fugacity $0<z\equiv e^{\beta\mu}<1$. Similarly, for Polychronakos statistics with $\alpha<0$ we have $0<|\alpha|z<1$, as we will see in Sec.~\ref{sec:polychronakos}. On the other hand, if the occupation of a level is bounded ($\kappa>0$, finite $q$, $\alpha>0$), there is no restriction on the fugacity.

We can now eliminate the temperature in favor of $y$. The energy and the entropy then become functions of $N$ and of only one parameter, $t=\beta\mu$:
\be
U=N^{\beta_U}\Phi(t),
\qquad
S=N\Psi(t).
\label{eq:param}
\ee
Here we have defined
\be
\Phi=\frac{f_{d/2+1}}{f_{d/2}^{\,\beta_U}},\qquad \Psi=\Big(1+\frac d2\Big)\frac{f_{d/2+1}}{f_{d/2}}-t,\qquad \beta_U=1+\frac2d.
\label{eq:PhiPsi}
\ee
Energies are measured in units of $\varepsilon_V=(d/2)(2\pi\hbar^2/m)V^{-2/d}$. In order to obtain the fundamental equation $S(U,N)$ we have to eliminate $t$ from Eq.~\eqref{eq:param}. This amounts to inverting $n\lambda_T^d=f_{d/2}(\beta\mu)$ for the fugacity, i.e.\ to passing from the natural variables $(T,V,\mu)$ of the grand ensemble to $(U,N)$ at fixed $V$. In general, this cannot be done in closed form. In $d=2$, however, the functions $\Phi$ and $\Psi$ are given by elementary functions and dilogarithms for the three statistics (see Secs.~\ref{sec:haldane-wu}--\ref{sec:polychronakos}), and Eq.~\eqref{eq:param} is then the exact fundamental equation in parametric form. In $d=3$ we use the same equation with polylogarithms or quadratures.\footnote{Note that we never need the inversion explicitly, since all derivatives of $S(U,N)$ follow exactly from Eq.~\eqref{eq:param} by the chain rule wherever $\Phi'\neq0$ (see Appendix~\ref{app:hessian}).}

Since $\Phi$ is invertible, as we will see below, $t$ depends on $U$ and $N$ only through the combination $U/N^{\beta_U}$. Equation~\eqref{eq:param} then implies
\be
S(\lambda^{\beta_U}U,\lambda N)=\lambda\,S(U,N),
\label{eq:quasihom}
\ee
so that $S$ is quasihomogeneous of degree $\beta_S=1$ with coefficients $\beta_U=1+2/d$ and $\beta_N=1$. Physically, this is the scaling at fixed $V$ that leaves the degeneracy $y$ unchanged. Note that the statistical parameters ($\kappa$, $q$, and $\alpha$ below) are fixed numbers that characterize the gas and not thermodynamic variables. The equilibrium manifold is therefore two-dimensional, with coordinates $E^a=(U,N)$. If we differentiate Eq.~\eqref{eq:quasihom} with respect to $\lambda$ at $\lambda=1$, we obtain the generalized Euler identity
\be
\beta_U U S_U + N S_N = S.
\label{eq:euler}
\ee
With $S_U=1/T$ and $S_N=-\mu/T$ this becomes $(1+2/d)U=TS+\mu N$, which is the usual relation $U+PV=TS+\mu N$ with $PV=2U/d$. It is easy to check the identity directly from Eq.~\eqref{eq:param} (see Appendix~\ref{app:hessian}). The only requirement is $\Phi'\neq0$. If we take $t=\beta\mu$ as a coordinate, Eqs.~\eqref{eq:recursion} and \eqref{eq:PhiPsi} give
\begin{gather}
\Phi'=y^{-2/d}\big(1-\beta_UA\big),\qquad \Psi'=\frac d2\big(1-\beta_UA\big),\nonumber\\
A\equiv\frac{f_{d/2+1}f_{d/2-1}}{f_{d/2}^2},
\label{eq:Aprime}
\end{gather}
so that $\Phi'\neq0$ is nothing but the stability condition $\beta_UA>1$ (see Sec.~\ref{subsec:metrics}). It is satisfied in the whole normal phase. In fact, after an integration by parts we have $f_\nu=\Gamma(\nu+1)^{-1}\int_0^\infty d\eta\,\eta^\nu(-d\bar n/d\eta)$, and for any $\bar n$ that decreases with energy the Cauchy--Schwarz inequality yields $A>\Gamma(d/2+1)^2/[\Gamma(d/2+2)\Gamma(d/2)]=1/\beta_U$.

From the Euler identity \eqref{eq:euler} we also see that the conformal factor of GTD is the entropy,
\be
\Sigma\equiv\beta_U U S_U+\beta_N NS_N=S .
\label{eq:Sigma}
\ee
This result is the same for the three statistics, because it follows only from the quasihomogeneity of the fundamental equation. It also means that GTD is sensitive to the value of the entropy itself and not only to its derivatives. As we will see in Sec.~\ref{sec:polychronakos}, this becomes important for Polychronakos statistics, where the entropy can vanish. We now have all the ingredients that we need to construct the metrics.

\subsection{Metrics and singularity conditions}
\label{subsec:metrics}

We now consider the GTD metrics induced on the equilibrium manifold \cite{Quevedo2007,QuevedoQuevedoSanchez2017}, which are given by
\begin{align}
g^{I}&=\Sigma\big(S_{UU}\,dU^2+2S_{UN}\,dU\,dN+S_{NN}\,dN^2\big),\nonumber\\
g^{II}&=\Sigma\big(-S_{UU}\,dU^2+S_{NN}\,dN^2\big),\label{eq:metrics}\\
g^{III}&=\beta_UUS_U\,S_{UU}\,dU^2+\big(\beta_UUS_U+NS_N\big)S_{UN}\,dU\,dN\nonumber\\
&\quad+NS_N\,S_{NN}\,dN^2,\nonumber
\end{align}
where the quasihomogeneous coefficients enter through $\Sigma$ and through the weights $\beta_UUS_U$ and $\beta_NNS_N$ of $g^{III}$.

Throughout the paper, $dU\,dN\equiv\frac12(dU\otimes dN+dN\otimes dU)$ denotes the symmetric product, which results from the pullback of the phase-space term $\sum_a\beta_aE^aI_a\,dE^a dI^a$. Consequently, the mixed component of the metric $g^{III}_{ab}$ is $g^{III}_{UN}=\frac12\Sigma S_{UN}$ in our convention.\footnote{One could also take $g^{III}_{UN}=\Sigma S_{UN}$. This would change the curvature of $g^{III}$, but not its reduced singularity condition introduced below, as we discuss in Sec.~\ref{sec:discussion}.} For comparison, we use the Ruppeiner metric $g^R=-(S_{UU}\,dU^2+2S_{UN}\,dU\,dN+S_{NN}\,dN^2)$ \cite{Ruppeiner1979,Ruppeiner1995}.
The second derivatives of $S(U,N)$ follow from Eq.~\eqref{eq:param} by the chain rule, and we list them in Appendix~\ref{app:hessian}. In the chart $t=\beta\mu$ they depend only on $y$, $A$, $\beta\mu$, and $r\equiv f_{d/2+1}/f_{d/2}=2U/(dNT)$. This means that the particular statistics enters the four metrics only through the functions $f_\nu$.

The determinants of the four metrics are
\begin{gather}
\det g^R=D_I,\qquad \det g^I=\Sigma^2D_I,\nonumber\\
\det g^{II}=-\Sigma^2D_{II},\qquad \det g^{III}=D_{III},
\label{eq:dets}
\end{gather}
with
\begin{gather}
D_I=S_{UU}S_{NN}-S_{UN}^2,\qquad D_{II}=S_{UU}S_{NN},\nonumber\\
D_{III}=x_Ux_N\,D_{II}-\tfrac14\Sigma^2\big(D_{II}-D_I\big),
\label{eq:Ddef}
\end{gather}
where $x_U\equiv\beta_UUS_U=\beta_UU/T$, $x_N\equiv NS_N=-\mu N/T$, and $\Sigma=x_U+x_N$. The singularity conditions $D_I=0$ and $D_{II}=0$ are related to the thermodynamic equilibrium conditions in the entropy representation. In fact, local stability requires $S_{UU}=-1/(T^2C_V)<0$ and $D_I=(\partial\mu/\partial N)_{T,V}/(T^3C_V)>0$, while $D_{II}$ involves the two diagonal responses separately. The function $D_{III}$ is the combination singled out by $g^{III}$. Unlike $D_I$ and $D_{II}$, it also depends on the first derivatives of $S$ through $x_U$, $x_N$, and $\Sigma$, while the mixed derivative enters only through $D_{II}-D_I=S_{UN}^2$. From Eq.~\eqref{eq:Aprime} and the second derivatives of Appendix~\ref{app:hessian} we then find
\begin{gather}
D_I=\frac{y^{4/d}}{N^{2\beta_U}(\beta_UA-1)},\qquad
D_{II}=\frac{\beta_UA\,y^{4/d}}{N^{2\beta_U}(\beta_UA-1)^2},\nonumber\\
D_{III}=\frac{N^{2-2\beta_U}y^{4/d}\,B}{(\beta_UA-1)^2},
\label{eq:Dclosed}
\end{gather}
where the function $B$ is given by
\be
B=-\Big(1+\frac d2\Big)\beta_U\,rA\,\beta\mu-\frac{\Psi^2}{4}.
\label{eq:B}
\ee
We see that, for finite and nonzero values of $y$, $D_I$ and $D_{II}$ are positive and vanish only for $A\to\infty$. For Bose condensation in the range $2<d\le4$ this limit is reached, because $A\propto f_{d/2-1}=\partial y/\partial(\beta\mu)$ diverges as the lowest-level occupation diverges. In this regime we then have
\begin{align}
D_I=0&\iff D_{II}=0\iff \bar n(\varepsilon=0)\to\infty\nonumber\\
&\iff\text{Bose--Einstein condensation}.
\label{eq:BEC}
\end{align}
Therefore, in the dimensional range specified above, the thermodynamic equilibrium conditions become marginal at the zeros of $D_I$ and $D_{II}$, and by Eq.~\eqref{eq:BEC} this happens at condensation. The upper bound on the dimension appears because for $d>4$ the function $f_{d/2-1}$ is finite at $z=1$, so that $A$ stays finite at condensation. In physical space the range $2<d\le4$ means $d=3$ only.\footnote{A uniform Bose gas, ideal or interacting, does not condense at nonzero temperature for $d\le2$ \cite{Hohenberg1967}.}

For the metric $g^{III}$ the vanishing of $D_{III}$ alone is not a suitable singularity condition. Compatibility among the singularities of the three GTD metrics requires that $D_{III}=0$ hold together with $D_I=0$ \cite{QuevedoQuevedoSanchez2022}. Since $D_{II}-D_I=S_{UN}^2$, we can write Eq.~\eqref{eq:Ddef} as
\be
D_{III}=x_Ux_N\,D_I-\tfrac14\,(x_U-x_N)^2\,S_{UN}^2 ,
\label{eq:D3id}
\ee
so that at $D_I=0$ the determinant of $g^{III}$ vanishes only if $S_{UN}=0$ or $x_U=x_N$. The second possibility does not occur for the gases studied here, since at condensation $x_U-x_N=N[(1+d/2)\,r+\beta\mu]>0$. The singularity condition of $g^{III}$ therefore reduces to the vanishing of the mixed second derivative, which in the chart $t=\beta\mu$ is given by (see Appendix~\ref{app:hessian})
\be
S_{UN}=\frac{y^{2/d}}{N^{\beta_U}(\beta_UA-1)}=0 .
\label{eq:SUN}
\ee
In the following we refer to Eq.~\eqref{eq:SUN} as the reduced condition III. Its physical meaning can be understood from the relation $S_{UN}=-T^{-2}(\partial T/\partial N)_{U,V}$, which shows that at $S_{UN}=0$ we can add particles at fixed energy and volume without changing the temperature. This is what happens in the condensed phase of an ideal Bose gas, where $U$ depends on $T$ and $V$ only. Like $D_I$ and $D_{II}$, $S_{UN}$ is positive in the normal phase and vanishes only for $A\to\infty$. We can then extend Eq.~\eqref{eq:BEC} to
\begin{align}
D_I=0&\iff D_{II}=0\iff S_{UN}=0\nonumber\\
&\iff\text{Bose--Einstein condensation}.
\label{eq:BEC3}
\end{align}
This shows that the three GTD metrics have compatible singularities at condensation, where $S_{UN}\propto A^{-1}$. The remaining zeros of $D_{III}$, at which $D_I\neq0$, are degeneracies of $g^{III}$ alone. They are not shared by $g^I$ and $g^{II}$, are not related to any response function, and are excluded by the compatibility condition. For completeness, we describe them in Appendix~\ref{app:hessian}.

\subsection{Curvature and thermodynamic interpretation}
\label{subsec:curvature-general}

The scalar curvature of a two-dimensional metric has the form $\mathcal{R}=\mathcal{N}/(\det g)^2$, where the numerator is built from derivatives of the metric. Let us first consider the interior of the normal phase, where all the $f_\nu$ are finite. From Eq.~\eqref{eq:dets} we see that curvature singularities can then appear only at
\begin{itemize}
\item[--] the zeros of $D_I$, for $g^R$ and $g^I$;
\item[--] the zeros of $D_{II}$, for $g^{II}$;
\item[--] the zeros of $D_{III}$, for $g^{III}$, which compatibility restricts to the reduced condition \eqref{eq:SUN};
\item[--] the zeros of $\Sigma=S$, for $g^I$ and $g^{II}$.
\end{itemize}

We have computed the four scalars symbolically for arbitrary $\Phi$, $\Psi$, and $\beta_U$, using Brioschi's formula and, independently, the Christoffel symbols.\footnote{As a further check, the figures were computed a third time in the chart $(\beta,\beta\mu)$, in which $g^R$ is the Hessian of $\ln\Xi$.} The explicit expressions are given in Appendix~\ref{app:rup}. We use the sign convention in which a sphere has positive curvature. With this convention the ideal Bose gas has $\Rup>0$ and the ideal Fermi gas has $\Rup<0$, as in Refs.~\cite{JanyszekMrugala1990,Mirza2010}. Note also that under $N\to\lambda N$ at fixed $t$ we have $g^R\to\lambda g^R$ and $g^{I,II,III}\to\lambda^2g^{I,II,III}$. This means that $N\Rup$ and $N^2\mathcal{R}^{I,II,III}$ depend only on the state of the gas, and these are the quantities that we show in the figures.

Before we consider each gas separately, let us mention some results that hold for every statistics of the class \eqref{eq:param}. The Ruppeiner scalar curvature reduces to the simple expression (see Appendix~\ref{app:rup})
\begin{gather}
N\Rup=\frac{d+2}{4}\,\frac{A'}{\Psi'^2}=\frac{d+2}{d^2}\,\frac{A'}{(1-\beta_UA)^2},\nonumber\\
A'=\frac{dA}{d(\beta\mu)}.
\label{eq:Rcompact}
\end{gather}
The metric $g^I=-\Sigma g^R$ is conformal to the Ruppeiner metric, and from the transformation of the curvature under a conformal rescaling in two dimensions we have
\be
\mathcal{R}^I=-\frac1S\Big[\Rup-\Delta_R\ln S\Big],
\label{eq:conformal}
\ee
where $\Delta_R$ is the Laplace--Beltrami operator of $g^R$. We see that the curvature of $g^I$ contains one contribution from the Ruppeiner curvature and another one from the derivatives of the conformal factor. Which of them is more important depends on the thermodynamic state. Finally, for the classical ideal gas, for which $f_\nu=z$ for all $\nu$, we find exactly
\begin{align}
&\Rup=0,\qquad N^2\mathcal{R}^I=-\frac{d+2}{2\Psi^3},\qquad N^2\mathcal{R}^{II}=-\frac{1}{\Psi^3},\nonumber\\
&N^2\mathcal{R}^{III}=\frac{128(d+2)^3}{\big[4d(\beta\mu)^2+4(d+2)(d+4)\beta\mu+d(d+2)^2\big]^2},
\label{eq:classical}
\end{align}
with $\Psi=1+d/2-\beta\mu$. While the Ruppeiner curvature vanishes for the classical gas, on the $(U,N)$ manifold the GTD scalars have a classical background that does not depend on the statistics. The double poles of $\mathcal{R}^{III}$ are located at the two points where $D_{III}$ vanishes with $D_I\neq0$ (see Appendix~\ref{app:hessian}), and they are excluded by the compatibility condition. Quantum statistics then enters the GTD scalars as a correction to this background of relative order $n\lambda_T^d$.

One must keep in mind that the zeros of the functions $D_A$, the degeneracies of the metrics, and the curvature singularities are not the same. According to Eq.~\eqref{eq:dets}, the metrics degenerate at the zeros of $D_A$ and, for $g^I$ and $g^{II}$, also where $S=0$. In the interior of the normal phase curvature singularities can only occur at such degeneracies. At the boundary of the normal phase, however, $\mathcal N$ can diverge as well.\footnote{For example, for $4<d\le6$ the function $f_{d/2-2}$, and with it $A^\prime$, diverges at $z=1$ while $A$ stays finite. The curvatures of $g^R$, $g^I$, and $g^{II}$ of the Bose gas then diverge at condensation even though $D_I$, $D_{II}$, and $S_{UN}$ do not vanish there.} In all the cases studied below every degeneracy turns out to be a curvature singularity of the corresponding metric, but the strength of the divergence depends on the metric. The zeros of $D_I$ and $D_{II}$, together with the solutions of the reduced singularity condition III, correspond to the divergence of a thermodynamic response function and signal the onset of condensation.

Bose--Einstein condensation in an ideal gas can be achieved in different ways. The most common procedure is to keep the volume fixed and vary the temperature, which leads to a critical temperature. Alternatively, we can keep the temperature fixed and compress the gas until a critical volume is reached. This second procedure is particularly interesting because it shows directly that the particles in the condensate do not contribute to the total entropy of the system, and that only the fraction occupying excited states contributes. As we will see from Eq.~\eqref{eq:polymap}, the situation is slightly different for Polychronakos statistics with $-1<\alpha<0$, where each condensed particle contributes the constant $\ln|\alpha|$. The absence of Bose--Einstein condensation in one and two dimensions can be understood from the low-energy behavior of the density of states, which prevents the saturation of the excited states at finite temperature. Of course, these considerations are valid for homogeneous ideal Bose gases in the thermodynamic limit.\footnote{When interactions are present, the analysis requires special care because the interaction potentials modify the Hamiltonian and, consequently, the grand partition function, the grand potential, and the remaining thermodynamic potentials.}

\section{Haldane--Wu statistics}
\label{sec:haldane-wu}

\subsection{Distribution and fundamental equation}
\label{subsec:hw-thermodynamics}

We begin with Haldane--Wu statistics, which is characterized by an exclusion parameter $\kappa\in[0,1]$, with $\kappa=0$ for bosons and $\kappa=1$ for fermions. The distribution was derived by Wu and is given by \cite{Haldane1991,Wu1994}
\begin{gather}
\bar n=\frac{1}{w+\kappa},\qquad w^\kappa(1+w)^{1-\kappa}=e^{\beta(\varepsilon-\mu)},\nonumber\\
\ln\Xi=\sum_{\rm levels}\ln\frac{1+w}{w}.
\label{eq:wu}
\end{gather}
We see that the occupation is bounded, $\bar n\le1/\kappa$. At the lowest energy level we have $\bar n(0)=1/(w_0+\kappa)$, where $w_0$ is the value of $w$ at $\varepsilon=0$. We will also need the dilute limit. For large $e^{\beta(\varepsilon-\mu)}$ we have $w=e^{\beta(\varepsilon-\mu)}-(1-\kappa)+\dots$. In terms of $u=ze^{-\beta\varepsilon}$, with $z=e^{\beta\mu}$, we then obtain
\begin{gather}
\bar n=u+(1-2\kappa)u^2+\tfrac12(3\kappa-1)(3\kappa-2)u^3+O(u^4),\nonumber\\
f_\nu=z+(1-2\kappa)\frac{z^2}{2^\nu}+O(z^3).
\label{eq:hwseries}
\end{gather}
If we write $\ln\Xi=(V/\lambda_T^d)(z-A_2z^2+\dots)$, we find the second virial coefficient $A_2=(2\kappa-1)/2^{d/2+1}$, in agreement with Ref.~\cite{MurthyShankar1994}. The derivation of Eq.~\eqref{eq:wu} from Haldane's state counting is summarized in Appendix~\ref{app:hw}.

Let us now consider the case $d=2$. From Eq.~\eqref{eq:wu} we have $\bar n\,dx/x=dw/[w(1+w)]$ with $x=e^{\beta(\varepsilon-\mu)}$, and all integrals become elementary in $w$ (see Appendix~\ref{app:hw}). We find $y=\ln[(1+w_0)/w_0]$, i.e.\ $w_0=1/(e^y-1)$, and
\begin{gather}
U=N^2\Big[v(y)+\frac\kappa2\Big],\qquad S=N\big[2y\,v(y)+L(y)\big],\nonumber\\
v=\frac{\Li_2(1-e^{-y})}{y^2},\qquad L=-\ln\big(1-e^{-y}\big),
\label{eq:hw2d}
\end{gather}
in units of $\varepsilon_V=2\pi\hbar^2/mV$. Interestingly, the entropy does not depend on $\kappa$. We can then eliminate $y$ to obtain
\be
U(S,N;\kappa)=U_B(S,N)+\frac{\kappa}{2}N^2,
\label{eq:hwclosed}
\ee
where $U_B$ is the energy of the two-dimensional Bose gas. Therefore, the exclusion parameter enters the fundamental equation only through a single additive term. For $\kappa=1$ this is the known shift between the two-dimensional Fermi and Bose gases \cite{May1964}. In $d=3$, on the other hand, we obtain the $f_\nu$ by quadrature from Eq.~\eqref{eq:fnu}, using $w$ as integration variable and Eq.~\eqref{eq:recursion} for $\nu\le0$. To first order in the fugacity, Eqs.~\eqref{eq:thermo} and \eqref{eq:hwseries} give
\be
\frac SN=\frac52-\ln\big(n\lambda_T^3\big)-(1-2\kappa)\frac{n\lambda_T^3}{2^{7/2}}+O\big((n\lambda_T^3)^2\big),
\label{eq:hwQZ}
\ee
which is the fundamental equation of Ref.~\cite{ZaldivarQuevedo2023} with $\varepsilon=\pm1$ replaced by $2\kappa-1$. That expansion was set up for the semiclassical regime, and its leading term is the Sackur--Tetrode entropy. Quasihomogeneity follows from Eq.~\eqref{eq:quasihom}.
The Euler identity \eqref{eq:euler} also holds identically, and in $d=2$ it is easy to check it from Eq.~\eqref{eq:hw2d}. We have $S_U=y/N=1/T$ and $S_N=L-\kappa y=-\mu/T$, since $\beta\mu=\kappa y-L$. This gives $2US_U+NS_N=N(2yv+L)=S$, and therefore $\Sigma=S$.
\subsection{Metrics and singularity conditions}
\label{subsec:hw-equilibrium}

\begin{figure*}[t]
\centering
\includegraphics[width=\textwidth]{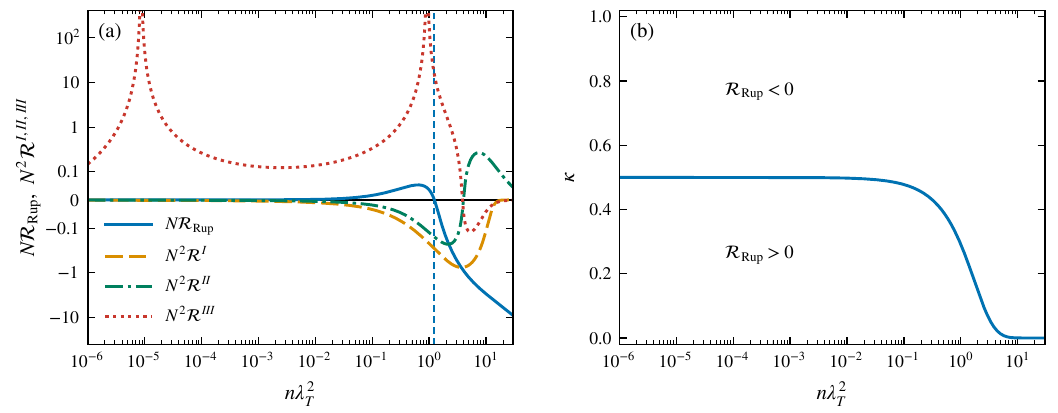}
\caption{Haldane--Wu statistics in $d=2$. (a) Scalar curvatures $N\Rup$ (solid), $N^2\mathcal{R}^{I}$ (dashed), $N^2\mathcal{R}^{II}$ (dash-dotted), and $N^2\mathcal{R}^{III}$ (dotted) against the degeneracy $n\lambda_T^2$ for $\kappa=1/4$, from Eqs.~\eqref{eq:hw2d} and \eqref{eq:metrics}. The vertical axis is linear for $|\mathcal{R}|\lesssim0.05$ and logarithmic beyond ($\mathrm{arcsinh}$ scale). The vertical dashed line marks the sign change of $\Rup$; the two poles of $\mathcal{R}^{III}$ are excluded by the compatibility condition (Sec.~\ref{subsec:metrics}). (b) Exclusion parameter $\kappa_0$ at which $\Rup=0$, given by Eq.~\eqref{eq:k0}. The curve separates boson-like ($\Rup>0$) from fermion-like ($\Rup<0$) states.}
\label{fig:hw2d}
\end{figure*}

We can now obtain the metrics \eqref{eq:metrics} from Eq.~\eqref{eq:hessian}. In $d=2$ the functions that we need are explicit,
\be
r=y\Big(v+\frac\kappa2\Big),\qquad A=\frac{v+\kappa/2}{\kappa+w_0},\qquad \beta\mu=\kappa y-L(y),
\ee
and $A'$ follows from $d w_0/d(\beta\mu)=-w_0(1+w_0)/(w_0+\kappa)$.
Since the occupation of the lowest level cannot exceed $1/\kappa$, $A$ is bounded for every $\kappa>0$, and from Eq.~\eqref{eq:BEC} we see that $D_I$ and $D_{II}$ never vanish. This means that the exclusion gas satisfies the thermodynamic equilibrium conditions strictly, in any dimension. Only the Bose gas, $\kappa=0$, in $d=3$ reaches $A\to\infty$. This happens at condensation, where $A\simeq c\,w_0^{-1/2}$ with $c=\sqrt\pi\,\zeta(5/2)/\zeta(3/2)^2=0.3484$.

The same is true for the reduced condition III, because according to Eq.~\eqref{eq:SUN} $S_{UN}$ vanishes only for $A\to\infty$. Therefore, for $\kappa>0$ none of the three singularity conditions is satisfied in the normal phase, while for $\kappa=0$ in $d=3$ all three are satisfied at condensation.
\subsection{GTD curvature}
\label{subsec:hw-curvature}

In Fig.~\ref{fig:hw2d}(a) we show the four scalars for $\kappa=1/4$. In agreement with the reduced condition III, the three GTD metrics have no common singularity. The two poles of $\mathcal{R}^{III}$, at $n\lambda_T^2=8.66\times10^{-6}$ and $0.919$, are points where $D_{III}$ vanishes with $D_I\neq0$, and they are excluded by the compatibility condition. In the dilute regime $\mathcal{R}^I$ and $\mathcal{R}^{II}$ follow the classical background \eqref{eq:classical}, and the exclusion parameter appears only as a small correction. For example, at $n\lambda_T^2=10^{-3}$ we find $N^2\mathcal{R}^I\Psi^3=-2.00049$, $-2.00000$, and $-1.99949$ for $\kappa=0$, $\frac12$, and $1$, respectively. At higher degeneracy $\mathcal{R}^{II}$ and $\mathcal{R}^{III}$ change sign, while $\mathcal{R}^I$ stays negative.

\begin{figure*}[t]
\centering
\includegraphics[width=\textwidth]{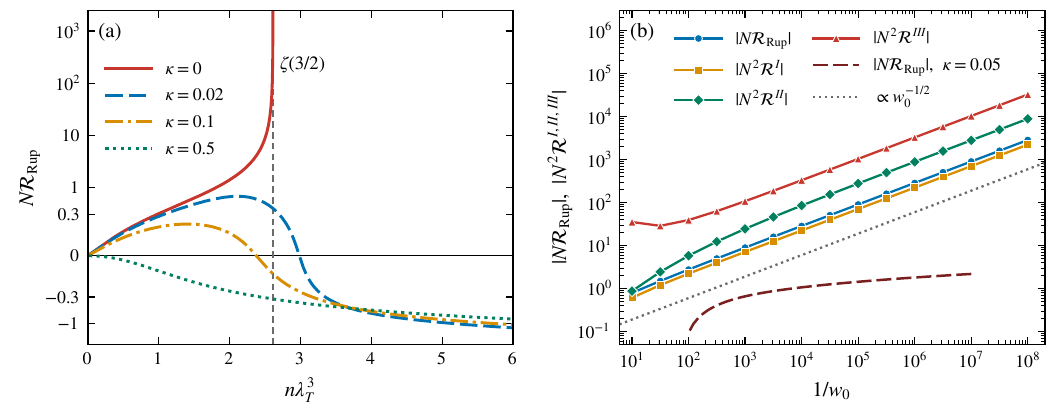}
\caption{Haldane--Wu statistics in $d=3$. (a) Ruppeiner curvature against the degeneracy for $\kappa=0$ (Bose gas), $0.02$, $0.1$, and $0.5$ ($\mathrm{arcsinh}$ scale, linear for $|N\Rup|\lesssim0.1$). The vertical line is the condensation point of the Bose gas, $n\lambda_T^3=\zeta(3/2)$; only the Bose curve diverges. (b) Approach to condensation at $\kappa=0$ (from left to right): the absolute values of the four curvatures diverge with the common exponent $w_0^{-1/2}\propto(T-T_c)^{-1}$ (dotted guide). The dashed curve is $|N\Rup|$ for $\kappa=0.05$ on its negative branch; it grows only logarithmically in $1/w_0$.}
\label{fig:hw3d}
\end{figure*}

For $\kappa=0$ all four scalars diverge at condensation with the same exponent, as can be seen in Fig.~\ref{fig:hw3d}(b). Numerically, each scalar grows by a factor of $3.16$ per decade of $w_0$, which means that $\mathcal{R}\propto w_0^{-1/2}$ near condensation.\footnote{Between $w_0=10^{-7}$ and $10^{-8}$ we find the factors $3.163$, $3.162$, $3.165$, and $3.162$ for $\Rup$, $\mathcal{R}^I$, $\mathcal{R}^{II}$, and $\mathcal{R}^{III}$, respectively, to be compared with $\sqrt{10}=3.162$.} Since $y_c-y\simeq2\sqrt{\pi w_0}$ with $y_c=\zeta(3/2)$, at fixed density we have $\mathcal{R}\propto(T-T_c)^{-1}$. The amplitudes are
\begin{gather}
N\Rup\simeq\frac{\zeta(3/2)^2}{10\sqrt\pi\,\zeta(5/2)}\,w_0^{-1/2}=0.2870\,w_0^{-1/2},\nonumber\\
N^2\mathcal{R}^I\simeq-\frac{N\Rup}{\Psi_c}=-0.2236\,w_0^{-1/2},
\label{eq:bec-amp}
\end{gather}
where $\Psi_c=\frac52\zeta(5/2)/\zeta(3/2)=1.2838$ is the entropy per particle at condensation. The second relation follows from Eq.~\eqref{eq:conformal}, where the term inherited from the Ruppeiner curvature dominates near condensation. For $g^{II}$ and $g^{III}$ we find $N^2\mathcal{R}^{II}\simeq-0.894\,w_0^{-1/2}$ and $N^2\mathcal{R}^{III}\simeq3.29\,w_0^{-1/2}$. It is important to notice that these divergences are a property of the thermodynamic limit. At finite $N$ the occupation of the lowest level, which is not contained in the integral \eqref{eq:fnu}, removes the singularity \cite{PessoaCafaro2021,Pessoa2023}.\footnote{The maximum of $\Rup$ then decreases as $N^{-2/3}$ \cite{Pessoa2023}, which means that the maximum of $N\Rup$ grows as $N^{1/3}$ and diverges only for $N\to\infty$.}

For every $\kappa>0$, on the other hand, the curvatures stay finite. This can be seen for $\Rup$ in Fig.~\ref{fig:hw3d}(a). The $\kappa=0.02$ curve has a smooth maximum $N\Rup=0.684$ at $n\lambda_T^3\simeq2.1$, before the ideal-Bose condensation point, and changes sign at $n\lambda_T^3\simeq3.0$. For $\kappa=0.05$ we find $|N\Rup|<2.2$ over $10^{-7}<w_0<10^{-1}$. For $\kappa>0$ the gas becomes degenerate as $w_0\to0$, and $|N\Rup|$ grows only in proportion to $\beta\mu\simeq\kappa\ln(1/w_0)$. This is similar to the curvature of the degenerate Fermi gas, which diverges only as $T\to0$.

\subsection{Comparison with thermodynamic geometry}
\label{subsec:hw-comparison}

Let us now look at the dilute limit. If we insert the fugacity expansion $f_\nu=z-2^{d/2+1-\nu}A_2z^2+O(z^3)$ into Eq.~\eqref{eq:Rcompact}, we obtain $A=1-A_2z+O(z^2)$ and, for any statistics of the class \eqref{eq:param} (see Appendix~\ref{app:rup}),
\be
N\Rup=-\frac{d+2}{4}\,A_2\,n\lambda_T^d+O\big((n\lambda_T^d)^2\big).
\label{eq:virial}
\ee
Therefore, the leading Ruppeiner curvature is proportional to the negative of the second virial coefficient, with a dimension-dependent proportionality factor. For Haldane--Wu statistics this means that the dilute curvature changes sign at $\kappa=1/2$. We will come back to this point in Sec.~\ref{sec:discussion}, where we compare the three statistics. At finite degeneracy the sign change moves to other values of $\kappa$, and in $d=2$ we can find the zero of $\Rup$ exactly,
\begin{gather}
\kappa_0(y)=\frac{2(Evy-2Ev+2v+1)}{4E^2v-8Ev-Ey-2E+4v+2},\nonumber\\
E=e^y,\qquad
\kappa_0=\frac12-\frac29\,n\lambda_T^2+O\big((n\lambda_T^2)^3\big),
\label{eq:k0}
\end{gather}
with $\kappa_0=0.292$ at $n\lambda_T^2=1$ and $0.146$ at $n\lambda_T^2=2$. The full curve is plotted in Fig.~\ref{fig:hw2d}(b). These results agree with Ref.~\cite{Mirza2010}, where the sign change is found at $\kappa=1/2$ in the classical limit and a curvature singularity appears only at $\kappa=0$.

We see that $\Rup$ changes sign both with $\kappa$ and with the degeneracy. However, this does not happen for $\mathcal{R}^I$, although $g^I$ is conformal to $g^R$. The reason is that the term $\Delta_R\ln S$ in Eq.~\eqref{eq:conformal} dominates wherever $\Rup$ is small, and this is where the sign of $\Rup$ changes. Near condensation the relation is reversed and all four scalars share the divergence. As we have seen, the poles of $\mathcal{R}^{III}$ at the zeros of $D_{III}$ with $D_I\neq0$ are excluded by the compatibility condition. The three singularity conditions, like the curvature of the Ruppeiner metric, therefore single out only condensation. In the Bose and Fermi limits our results reduce to those of the corresponding ideal quantum gases, and the fugacity expansion \eqref{eq:hwQZ} reduces to that of Ref.~\cite{ZaldivarQuevedo2023}.
\section{Gentile statistics}
\label{sec:gentile}

\subsection{Distribution and fundamental equation}
\label{subsec:gentile-thermodynamics}

\begin{figure*}[t]
\centering
\includegraphics[width=\textwidth]{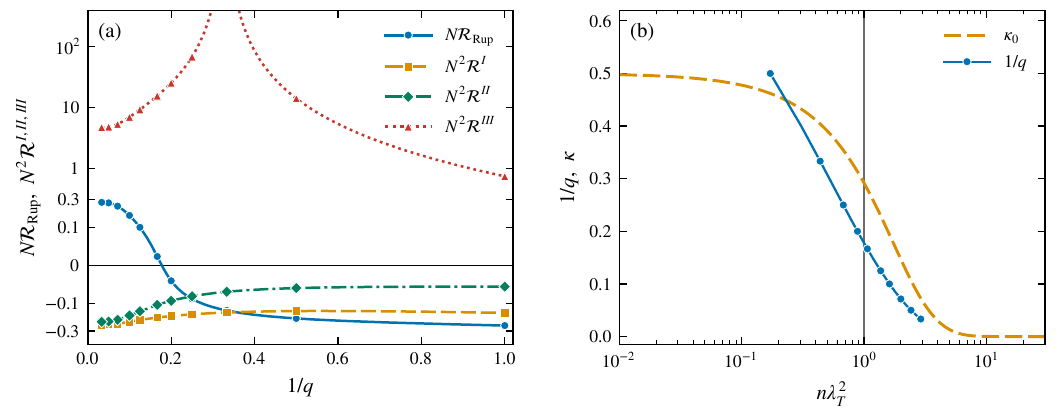}
\caption{Gentile statistics in $d=2$. (a) Scalar curvatures at fixed degeneracy $n\lambda_T^2=1$ against $1/q$ ($\mathrm{arcsinh}$ scale, linear for $|\mathcal{R}|\lesssim0.05$). Symbols: integer $q$; curves: analytic continuation to real $q\ge1$. The pole of $\mathcal{R}^{III}$ near $q=3.03$ is excluded by the compatibility condition (Sec.~\ref{subsec:metrics}); the value at $q=3$, $N^2\mathcal{R}^{III}=3.0\times10^4$, lies outside the plotted range. (b) Degeneracy at which $\Rup$ changes sign, for integer $q$ (circles) and its continuation to real $q$ (solid line). The dashed curve is the Haldane--Wu locus $\kappa_0$ of Eq.~\eqref{eq:k0}, to be compared at $\kappa=1/q$. The vertical line marks $n\lambda_T^2=1$, the value used in panel (a).}
\label{fig:gentile}
\end{figure*}

In Gentile statistics a level can hold at most $q$ particles \cite{Gentile1940,Gentile1942}, with $q=1$ for fermions and $q\to\infty$ for bosons. Each level then contributes the factor $\Xi_i=\sum_{j=0}^{q}u^j=(1-u^{q+1})/(1-u)$ to the grand partition function, where $u=ze^{-\beta\varepsilon}$, and we have
\begin{gather}
\bar n=\frac{1}{x-1}-\frac{q+1}{x^{q+1}-1},\nonumber\\
f_\nu=\Li_\nu(z)-(q+1)^{1-\nu}\,\Li_\nu\big(z^{q+1}\big),
\label{eq:gentile}
\end{gather}
with $x=1/u$. Since $\bar n\le q$, there is no restriction on the fugacity. For $z>1$ the imaginary parts of the two polylogarithms cancel identically.\footnote{Depending on the representation of the polylogarithm, analytic continuation may be required in order to evaluate the thermodynamic functions outside the convergence domain of the corresponding series.}

The maximum occupation number $q$ determines the statistical properties of the gas, which can exhibit either boson-like or fermion-like behavior depending on the thermodynamic regime. The Bose limit is approached for large values of $q$. In practice, how large $q$ must be to reproduce Bose--Einstein statistics within its physical domain depends on the numerical accuracy that we need and on the thermodynamic state under consideration.

For $q\ge2$ the bound on the occupation first enters $f_\nu$ at order $z^{q+1}$. Therefore, $A_2=-1/2^{d/2+1}$ takes the Bose value for every $q\ge2$, while $A_2=+1/2^{d/2+1}$ for $q=1$. The derivation of Eq.~\eqref{eq:gentile} from the grand partition function is given in Appendix~\ref{app:gentile}.

In $d=2$ it is useful to define $F(z)=\Li_2(z)-\Li_2(z^{q+1})/(q+1)$ and $G(z)=\ln[(1-z^{q+1})/(1-z)]$. We then have $n\lambda_T^2=G$, $zF'=G$, and
\be
U=N^2\,\frac{F}{G^2},\qquad S=N\Big(\frac{2F}{G}-\ln z\Big).
\label{eq:gentile2d}
\ee
This is the exact fundamental equation in parametric form, with $z$ as the parameter, and its quasihomogeneity follows from Eq.~\eqref{eq:quasihom}.
From Eq.~\eqref{eq:gentile2d} we also obtain $S_U=G/N=1/T$ and $S_N=-\ln z=-\mu/T$. This gives $2US_U+NS_N=S$, and therefore $\Sigma=S$.
\subsection{Metrics and singularity conditions}
\label{subsec:gentile-equilibrium}

The metrics follow again from Eq.~\eqref{eq:hessian}, with $f_\nu$ from Eq.~\eqref{eq:gentile}. In $d=2$ we have $r=F/G$ and $A=zFG'/G^2$.
For finite $q$, the occupation of every single-particle level is bounded by $q$. Consequently, the Bose condensation singularity is absent, and the functions $D_I$ and $D_{II}$ remain nonzero throughout the normal thermodynamic domain. From Eq.~\eqref{eq:SUN} we see that the reduced condition III is never satisfied either. Therefore, none of the three singularity conditions is satisfied in the normal phase.
Since a Gentile gas with large $q$ behaves almost like a Bose gas, the absence of condensation deserves a comment. If we set $z=1$ in $n\lambda_T^3=f_{3/2}(z)$, as we do for bosons, we obtain the temperature
\be
T_q=\frac{2\pi\hbar^2}{m}\left[\frac{n}{\big(1-(q+1)^{-1/2}\big)\zeta(3/2)}\right]^{2/3},
\label{eq:Tq}
\ee
which tends to the Bose value as $q\to\infty$. For finite $q$, however, $z=1$ is not a special point. The occupation of the lowest level never exceeds $q$ (it equals $q/2$ at $z=1$), so the ground state cannot hold a finite fraction of the particles, and the fugacity can grow beyond one. Then $f_{3/2}(z)$ increases smoothly through $z=1$ and without bound. For example, for $q=2$ we have $f_{3/2}=1.10$, $2.07$, $6.13$, and $15.5$ at $z=1$, $2$, $10$, and $100$. Therefore, every density can be accommodated in the excited states, and nothing happens at $T_q$. For $q=1$ the same construction would even assign a critical temperature to the ideal Fermi gas. The Bose--Einstein transition is recovered in the unrestricted-occupation limit $q\to\infty$. In the thermodynamic limit, the occurrence of condensation depends on how the occupation bound scales with the particle number \cite{DaiXie2004,DaiXie2009} (see Appendix~\ref{app:gentile}).

\subsection{GTD curvature}
\label{subsec:gentile-curvature}

In Fig.~\ref{fig:gentile}(a) we show the four scalars at fixed degeneracy $n\lambda_T^2=1$ as functions of $1/q$. The curvatures $\mathcal{R}^I$ and $\mathcal{R}^{II}$ are negative throughout, while $\mathcal{R}^{III}$ is positive and develops a pole at $q\simeq3.03$ in the analytic continuation to real $q$. Since the physical Gentile parameter is an integer, a physical Gentile gas never reaches this pole, although the value $q=3$ lies close to it and gives $N^2\mathcal{R}^{III}=3.0\times10^4$. In any case, at this pole $D_{III}$ vanishes with $D_I\neq0$, and it is excluded by the compatibility condition.

\subsection{Comparison with thermodynamic geometry}
\label{subsec:gentile-comparison}

From Eq.~\eqref{eq:virial} we see that in the dilute limit $N\Rup/n\lambda_T^2$ tends to $-A_2$, which equals $-1/4$ for $q=1$ and $+1/4$ for every $q\ge2$. In the dilute regime all Gentile gases with $q\ge2$ are exactly as boson-like as the Bose gas, and no intermediate value is attained. Therefore, Gentile statistics does not interpolate between bosons and fermions, and it has no analogue of the semion point. At finite degeneracy, however, there is a crossover to $\Rup<0$. It occurs at $n\lambda_T^{2*}=0.171$, $0.437$, $0.676$, $1.064$, $1.611$, and $2.906$ for $q=2$, $3$, $4$, $6$, $10$, and $30$, respectively, and we plot these points in Fig.~\ref{fig:gentile}(b) to show how the position of the crossover depends on $q$. This is consistent with the mostly positive classical curvature reported in Refs.~\cite{Oshima1999,Mirza2010}.

At $n\lambda_T^2=1$ the Ruppeiner curvature changes sign at $q=5.63$, whereas $\mathcal{R}^I$ and $\mathcal{R}^{II}$ keep their sign, as can be seen in Fig.~\ref{fig:gentile}(a). Apart from the excluded pole of $\mathcal{R}^{III}$ near $q=3.03$, the GTD scalars depend smoothly on $q$. For $\mathcal{R}^I$ and $\mathcal{R}^{II}$ this dependence is weaker than for $\Rup$. While $\mathcal{R}^{II}$ is monotonic, $|\mathcal{R}^I|$ has a shallow minimum, with $N^2\mathcal{R}^I=-0.147$, $-0.137$, and $-0.145$ for $q=1$, $2$, and $3$, respectively.

\section{Polychronakos statistics}
\label{sec:polychronakos}

\subsection{Distribution and fundamental equation}
\label{subsec:poly-thermodynamics}

In the $\alpha$-statistics of Polychronakos a level with $j$ particles has the weight $W_j=\prod_{l=1}^{j-1}(1-l\alpha)/(l+1)$ \cite{Polychronakos1996}. This gives $\Xi_i=(1+\alpha u)^{1/\alpha}$, and the mean occupation is
\be
\bar n=\frac{1}{e^{\beta(\varepsilon-\mu)}+\alpha},\qquad -1\le\alpha\le1,
\label{eq:poly}
\ee
where $\alpha=-1$ corresponds to bosons, $\alpha=1$ to fermions, and $\alpha\to0$ to the Boltzmann gas. If $\alpha=1/k$, with $k$ an integer, the occupation is capped at $k$ as in Gentile statistics, but with weights $\binom kj k^{-j}$ instead of one.\footnote{For other values $\alpha>0$ some of the $W_j$ are negative \cite{Polychronakos1996}.} From Eq.~\eqref{eq:fnu} we obtain
\be
f_\nu=-\frac{\Li_\nu(-\alpha z)}{\alpha}.
\label{eq:polyf}
\ee
For $\alpha<0$ the fugacity is bounded, $z<1/|\alpha|$, and $\bar n(0)$ diverges as $z\to1/|\alpha|$. From the expansion $f_\nu=z-\alpha z^2/2^\nu+\alpha^2z^3/3^\nu+\dots$ we find $A_2=\alpha/2^{d/2+1}$.

We notice that Eq.~\eqref{eq:polyf} is the Bose function for $\alpha<0$, or the Fermi function for $\alpha>0$, at fugacity $|\alpha|z$ and divided by $|\alpha|$. Therefore, all ratios of the $f_\nu$ in Eq.~\eqref{eq:PhiPsi} are those of the Bose or Fermi gas at degeneracy $|\alpha|y$, while $\beta\mu=\ln(|\alpha|z)-\ln|\alpha|$. As a consequence,
\be
S_\alpha(U,N)=S_\mp\big(|\alpha|^{-2/d}U,N\big)+N\ln|\alpha|,
\label{eq:polymap}
\ee
where $S_-$ is the entropy of the ideal Bose gas and $S_+$ that of the ideal Fermi gas. This shows that Polychronakos statistics is thermodynamically equivalent to Bose or Fermi statistics up to a rescaling of the energy and a shift of the entropy per particle. In $d=2$ we can write the fundamental equation explicitly as
\begin{gather}
U=N^2\,\frac{-\Li_2\big(1-e^{\alpha y}\big)}{\alpha y^2},\nonumber\\
S=N\Big[\frac{-2\Li_2\big(1-e^{\alpha y}\big)}{\alpha y}-\ln\frac{e^{\alpha y}-1}{\alpha}\Big],
\label{eq:poly2d}
\end{gather}
which reduces to Eq.~\eqref{eq:hw2d} for $\alpha=-1$ ($\kappa=0$) and $\alpha=1$ ($\kappa=1$).
The Euler identity \eqref{eq:euler} holds here as well. Now $S_N=-\beta\mu$ contains the shift $\ln|\alpha|$, and therefore $\Sigma=S$ inherits the term $N\ln|\alpha|$.
\subsection{Metrics and singularity conditions}
\label{subsec:poly-equilibrium}

\begin{figure*}[t]
\centering
\includegraphics[width=\textwidth]{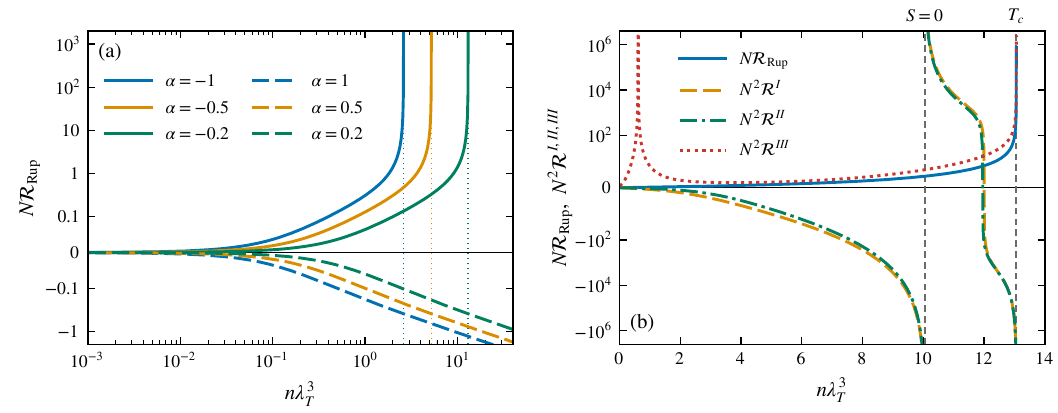}
\caption{Polychronakos statistics in $d=3$. (a) Ruppeiner curvature against the degeneracy for $\alpha<0$ (solid, boson-like) and $\alpha>0$ (dashed, fermion-like); equal colors have equal $|\alpha|$ ($\mathrm{arcsinh}$ scale, linear for $|N\Rup|\lesssim0.03$). Each curve is the Bose or Fermi curve with the degeneracy rescaled by $1/|\alpha|$; the vertical dotted lines mark condensation at $n\lambda_T^3=\zeta(3/2)/|\alpha|$. (b) The four curvatures for $\alpha=-0.2$ ($\mathrm{arcsinh}$ scale, linear for $|\mathcal{R}|\lesssim1$). The vertical dashed lines mark the zero of the entropy, $S=0$, and condensation, $T=T_c$. The pole of $\mathcal{R}^{III}$ at $n\lambda_T^3=0.614$ is excluded by the compatibility condition. The steep sign change of $\mathcal{R}^{I}$ and $\mathcal{R}^{II}$ near $n\lambda_T^3\simeq12$ is a regular zero.}
\label{fig:poly}
\end{figure*}

Equation~\eqref{eq:polymap} differs from the Bose or Fermi relation only by a linear rescaling of $U$ and a term linear in $N$. The Hessian of $S_\alpha$ is then the Bose or Fermi Hessian in rescaled coordinates, and the Ruppeiner metric is isometric to that of the Bose or Fermi gas at degeneracy $|\alpha|y$. This is not true for the GTD metrics, because $\Sigma=S$ and the weight $x_N=-N\beta\mu$ of $g^{III}$ contain the shift $N\ln|\alpha|$.

The functions $D_I$ and $D_{II}$ are those of the Bose or Fermi gas at degeneracy $|\alpha|y$, up to the constant factor $|\alpha|^{-4/d}$. Therefore, for $\alpha>0$ they never vanish, while for $\alpha<0$ they vanish at condensation, which in $d=3$ occurs at
\be
n\lambda_T^3=\frac{\zeta(3/2)}{|\alpha|},\qquad T_c=\frac{2\pi\hbar^2}{m}\Big[\frac{|\alpha|\,n}{\zeta(3/2)}\Big]^{2/3},
\label{eq:polyTc}
\ee
in agreement with Ref.~\cite{Mirza2010}. The reduced condition III, Eq.~\eqref{eq:SUN}, is satisfied at the same point for $\alpha<0$, since $A\to\infty$ at condensation, and never for $\alpha>0$.

For $|\alpha|<1$ there is an additional effect. Because of the weights $W_j<1$ the entropy per particle is shifted by $\ln|\alpha|<0$, and $S$ becomes negative at low temperature. If $T\to0$ is reached in the normal phase, i.e.\ for $\alpha>0$, or for $\alpha<0$ in $d=2$, we have $S\to N\ln|\alpha|$. The entropy vanishes where $\Psi_\mp(|\alpha|y)=\ln(1/|\alpha|)$, and from Eq.~\eqref{eq:dets} we see that $g^I$ and $g^{II}$ degenerate there. In $d=3$ with $\alpha<0$ this happens in the normal phase only if $|\alpha|<e^{-\Psi_c}=0.277$. For example, for $\alpha=-0.2$ we have $S=0$ at $n\lambda_T^3=10.05$. In $d=2$ the Bose and Fermi gases have the same entropy at equal degeneracy.\footnote{This is a consequence of their identical heat capacities \cite{May1964} and of the $\kappa$-independence of $S$ in Eq.~\eqref{eq:hw2d}.} In this case $S=0$ at $n\lambda_T^2=7.76$, $9.31$, and $15.25$ for $|\alpha|=\frac14$, $\frac12$, and $\frac34$, respectively, and for either sign of $\alpha$.
\subsection{Curvature and condensation}
\label{subsec:poly-curvature}

In Fig.~\ref{fig:poly}(b) we show the four scalars for $\alpha=-0.2$ in $d=3$. There are two distinct singular points. At $n\lambda_T^3=10.05$, where $S=0$, the curvatures $\mathcal{R}^I$ and $\mathcal{R}^{II}$ diverge and change sign. At condensation, $n\lambda_T^3=13.06$, all four scalars diverge. Only the latter is a thermodynamic singularity. The pole of $\mathcal{R}^{III}$ at $n\lambda_T^3=0.614$, where $D_{III}$ vanishes with $D_I\neq0$, is excluded by the compatibility condition.

As we have seen, for $-1\le\alpha<0$ and $d=3$ the gas condenses at the point given by Eq.~\eqref{eq:polyTc}, while for $\alpha\ge0$ it does not condense. At condensation $D_I$, $D_{II}$, and $S_{UN}$ vanish as for the Bose gas, so that the reduced condition III is satisfied as well.

\begin{table*}[t]
\caption{  Summary for the three statistics. $p$ is the statistics parameter normalized so that $p=0$ is Bose and $p=1$ Fermi. $A_2$ is the second virial coefficient in units of $2^{-d/2-1}$; the last two rows refer to $d=3$.}
\label{tab:compare}
\begin{ruledtabular}
\begin{tabular}{lccc}
 & Haldane--Wu & Gentile & Polychronakos\\
\hline
parameter, $p$ & $\kappa$ & $1/q$ & $(1+\alpha)/2$\\
$A_2\,2^{d/2+1}$ & $2\kappa-1$ & $-1$ ($q\ge2$), $+1$ ($q=1$) & $\alpha$\\
bound on $\bar n(0)$ & $1/\kappa$ & $q$ & $1/\alpha$ ($\alpha>0$), none ($\alpha<0$)\\
condensation ($d=3$) & $\kappa=0$ only & none & $\alpha<0$, $n\lambda_T^3=\zeta(3/2)/|\alpha|$\\
zeros of $D_I$, $D_{II}$ & condensation & none & condensation\\
reduced condition III, $S_{UN}=0$ & condensation & none & condensation\\
$S=0$ & no & no & yes, for $|\alpha|<1$ ($\alpha<0$, $d=3$: $|\alpha|<e^{-\Psi_c}$)\\
exponent of $\Rup$, $\mathcal{R}^{III}$ & $(T-T_c)^{-1}$ ($\kappa=0$) & --- & $(T-T_c)^{-1}$\\
exponent of $\mathcal{R}^{I}$, $\mathcal{R}^{II}$ & $(T-T_c)^{-1}$ ($\kappa=0$) & --- & $(T-T_c)^{-2}$ ($0<|\alpha|<1$, $|\alpha|\ne e^{-\Psi_c}$)\\
\end{tabular}
\end{ruledtabular}
\end{table*}

If we write $|\alpha|z=1/(1+w_0)$, the Ruppeiner scalar diverges exactly as for the Bose gas, $N\Rup\simeq0.2870\,w_0^{-1/2}\propto(T-T_c)^{-1}$, and $\mathcal{R}^{III}$ diverges with the same exponent. Interestingly, for every $|\alpha|<1$ the curvatures $\mathcal{R}^I$ and $\mathcal{R}^{II}$ diverge as $w_0^{-1}\propto(T-T_c)^{-2}$, i.e.\ faster than for the Bose gas.\footnote{The special value $|\alpha|=e^{-\Psi_c}$, for which the entropy vanishes at condensation, requires a separate asymptotic analysis.} We have checked that between $w_0=10^{-6}$ and $10^{-7}$ they grow by a factor of $10$, for $\alpha=-0.5$ and $-0.2$. The origin of this behavior is the entropy shift, which makes the chemical potential at condensation nonzero, $\beta\mu\to-\ln|\alpha|$.

The entropy shift enters $\mathcal{R}^I$ through the Laplacian term of Eq.~\eqref{eq:conformal}. As we show in Appendix~\ref{app:poly}, near condensation this term gives
\be
N^2\mathcal{R}^I\simeq\frac{\ln|\alpha|}{4\Psi_\alpha^2\,w_0},\qquad \Psi_\alpha=\Psi_c+\ln|\alpha|,
\label{eq:polyRI}
\ee
i.e.\ $-0.497\,w_0^{-1}$ for $\alpha=-0.5$ and $-3.79\,w_0^{-1}$ for $\alpha=-0.2$, in agreement with the numerical values.
For the Bose gas the same term stays finite, because $\beta\mu\to0$ at condensation.

\subsection{Comparison with thermodynamic geometry}
\label{subsec:poly-comparison}

\begin{figure*}[t]
\centering
\includegraphics[width=\textwidth]{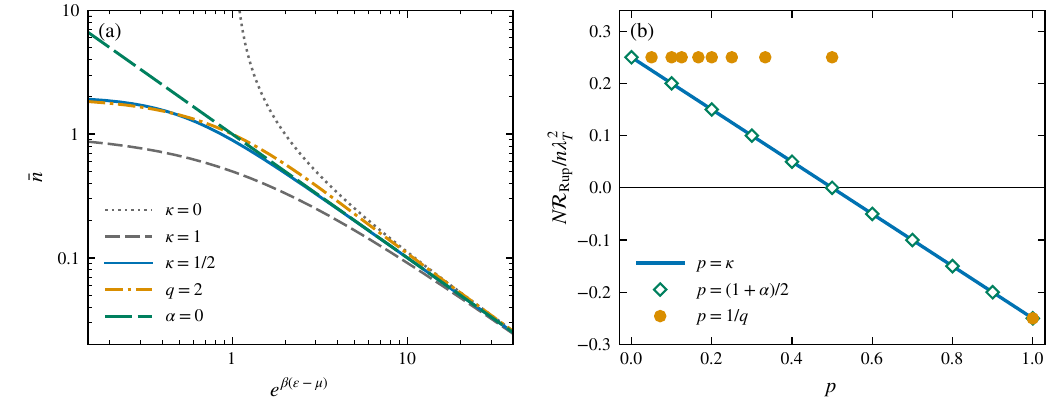}
\caption{The three statistics compared. (a) Mean occupation number at the midpoints $\kappa=1/2$ (Haldane--Wu), $q=2$ (Gentile), and $\alpha=0$ (Polychronakos, equal to the Boltzmann distribution), with the Bose ($\kappa=0$) and Fermi ($\kappa=1$) distributions in gray. (b) Dilute limit $n\lambda_T^2\to0$ of $N\Rup/n\lambda_T^2=-A_2$ in $d=2$, as given by Eq.~\eqref{eq:virial}, against the normalized statistics parameter $p$ of Table~\ref{tab:compare} ($p=0$: Bose, $p=1$: Fermi). Haldane--Wu (line) and Polychronakos (diamonds) statistics coincide; Gentile statistics (circles) takes the Bose value for every $q\ge2$.}
\label{fig:compare}
\end{figure*}

From Eq.~\eqref{eq:polymap} we have $N\Rup(\alpha;y)=N\Rup^{\mp}(|\alpha|y)$ exactly. As can be seen in Fig.~\ref{fig:poly}(a), the curvature has the sign of $-\alpha$ at all degeneracies and is singular only at $z=1/|\alpha|$ for $\alpha<0$, in agreement with Ref.~\cite{Mirza2010}. In the dilute limit $A_2=\alpha/2^{d/2+1}$ coincides with the Haldane--Wu value for $\alpha=2\kappa-1$, and this is why the two statistics fall on the same line in Fig.~\ref{fig:compare}(b). They start to differ at third order, where from Eqs.~\eqref{eq:hwseries} and \eqref{eq:poly} we find $\bar n_{\rm HW}-\bar n_{\alpha}=-\frac12\kappa(1-\kappa)u^3+O(u^4)$.

To summarize, in all four metrics condensation is a curvature singularity at a common zero of $D_I$, $D_{II}$, and $S_{UN}$. The location of condensation is the same for all metrics, while the exponents of $\mathcal{R}^I$ and $\mathcal{R}^{II}$ depend on the metric. The singularity at $S=0$ depends on the metric as well, and it is invisible to the Ruppeiner geometry, because $\Rup$ does not depend on the entropy shift $N\ln|\alpha|$.
\section{Discussion}
\label{sec:discussion}

Table~\ref{tab:compare} summarizes our results. We see in Fig.~\ref{fig:compare}(a) that the three statistics differ already in their occupation numbers, even at the parameter values that one could call their midpoints. For the geometry, however, what matters is the second virial coefficient and the bound on the occupation of the lowest level. The second virial coefficient fixes the curvature in the dilute limit through Eq.~\eqref{eq:virial}. Haldane--Wu and Polychronakos statistics have the same $A_2$ for $\alpha=2\kappa-1$ and interpolate linearly between bosons and fermions, while, as seen in Fig.~\ref{fig:compare}(b), Gentile statistics jumps from the Fermi value at $q=1$ to the Bose value for all $q\ge2$. The bound on the occupation, on the other hand, decides whether the gas can condense. If the occupation is bounded ($\kappa>0$, finite $q$, $\alpha>0$), the functions $D_I$ and $D_{II}$ never vanish and there is no condensation. If there is no bound ($\kappa=0$, $\alpha<0$), the gas condenses in three dimensions.

It is important to keep in mind which zeros have a physical meaning:
\begin{itemize}
\item[--] The functions $D_I=(\partial\mu/\partial N)_{T,V}/(T^3C_V)$ and $D_{II}$ vanish only where a response function diverges, and in our case this means condensation.
\item[--] The reduced condition III, $S_{UN}=0$, which follows from the compatibility of the three GTD metrics, is satisfied at the same points.
\item[--] The remaining zeros of $D_{III}$, which exist for every statistics including the classical gas, are degeneracies of $g^{III}$ alone and are excluded by compatibility.
\item[--] The zeros of the entropy of Polychronakos gases are shared by $g^I$ and $g^{II}$ and have no thermodynamic meaning.
\end{itemize}

The three GTD metrics do not carry the same information. The metric $g^I$ is conformal to the Ruppeiner metric and shares its singularity at condensation, but its sign is dominated by the classical background \eqref{eq:classical}. The metric $g^{II}$ behaves in a similar way, but involves only the diagonal responses. Finally, $g^{III}$ contains the weights $x_U$ and $x_N$. Its determinant $D_{III}$ also vanishes where $D_I\neq0$, and the position of these zeros depends on the coefficient of the mixed component of $g^{III}$, whose modification defines a different metric tensor. For example, with $g^{III}_{UN}=\Sigma S_{UN}$ we find $D_{III}=\Sigma^2D_I-(x_U^2+x_Ux_N+x_N^2)D_{II}$, which has no zeros in the normal phase, and $\mathcal{R}^{III}$ diverges at Bose condensation as $w_0^{-3/2}$. However, the reduced condition III is the same for both conventions. In fact, at $D_I=0$ the last expression becomes $-(x_U^2+x_Ux_N+x_N^2)S_{UN}^2$, which vanishes only for $S_{UN}=0$. Therefore, once the compatibility condition is taken into account, the singular set does not depend on this convention. One must still state which convention is used, since it affects the curvature itself.

It is also worth noting that the sign of the curvature depends on the metric. Only the Ruppeiner curvature follows the second virial coefficient, and its sign changes are not seen by $\mathcal{R}^I$ and $\mathcal{R}^{II}$. This means that the usual interpretation of the sign as an effective attraction or repulsion is a property of the Ruppeiner metric and is not Legendre invariant.

GTD and the Ruppeiner geometry are also different in their structure. The Ruppeiner geometry depends only on the Hessian of $S$ and does not see a shift $S\to S+s_0N$, while the GTD metrics depend on $S$ itself through $\Sigma$ and on $S_N$ through $x_N$. As we have seen for the Polychronakos gas, such a shift changes both the singular set and the critical exponents. Moreover, from Eq.~\eqref{eq:classical} we see that on the $(U,N)$ manifold the GTD scalars do not vanish for the classical gas. On the other hand, on the equilibrium manifold used in Ref.~\cite{ZaldivarQuevedo2023}, with coordinates $(T,V)$ at fixed $N$ (or equivalently $(U,V)$, since $U\propto NT$ for the Boltzmann gas), the Boltzmann gas is flat for the metric used there, and also for $g^I$, $g^{II}$, and $g^{III}$ if the weights are set to $\beta_U=\beta_V=1$. This shows that the background \eqref{eq:classical} is a property of the $(U,N)$ manifold, on which the quasihomogeneous structure \eqref{eq:quasihom} and the Euler identity \eqref{eq:euler} hold.

In summary, the location of condensation is fixed by the thermodynamic equilibrium conditions, including the reduced condition III, and is the same for all four metrics. On the other hand, the curvature sign, the singularities at $S=0$, and the critical exponents of $g^I$ and $g^{II}$ depend on the metric.

\section{Conclusions}
\label{sec:conclusions}

In this article we have studied ideal gases obeying Haldane--Wu, Gentile, and Polychronakos statistics by means of geometrothermodynamics, and we have compared the results with those obtained within Ruppeiner geometry. We showed that, even though the statistical distributions are different, the three statistics admit a common parametric representation of the fundamental equation, which can be expressed analytically in two spatial dimensions. The fundamental equation is quasihomogeneous and therefore satisfies a generalized Euler identity, which determines the conformal factor of the GTD metrics as $\Sigma=S$. We then showed that the singularity conditions of the three GTD metrics and the Ruppeiner scalar curvature can be expressed in terms of a single thermodynamic response function $A$.

The function $A$ has a clear physical meaning, since it is related to the isothermal compressibility and the ratio of the heat capacities through $A=P\kappa_T$ and $C_P/C_V=(1+2/d)A$, respectively. Therefore, singularity conditions I and II and the reduced singularity condition III are simultaneously satisfied when the isothermal compressibility diverges at finite, nonzero values of the degeneracy parameter. This establishes a direct relationship between the curvature singularities of the equilibrium space and the response of the gas to compression. In three spatial dimensions this divergence determines the onset of condensation for the Bose gas and for Polychronakos gases with $\alpha<0$. On the other hand, if there is a fixed finite upper bound on the occupation number, as in Haldane--Wu statistics with $\kappa>0$, Gentile statistics with finite $q$, and Polychronakos statistics with $\alpha>0$, the gas does not condense. In this sense, the compatibility of the three GTD metrics provides a geometric criterion for identifying condensation in the statistical systems considered here for $2<d\le4$.

In the dilute limit we found that the leading contribution to the Ruppeiner curvature is proportional to the negative of the second virial coefficient. Haldane--Wu and Polychronakos statistics agree to this order and interpolate linearly between the Bose and Fermi limits, whereas Gentile statistics reproduces the Bose value for every $q\geq2$. This result has an interesting physical implication. Gentile gases with $q\geq2$ exhibit the same effective statistical attraction as the Bose gas in the dilute regime, but they do not condense for any fixed finite value of $q$. Therefore, effective statistical attraction is not sufficient to generate condensation. By comparing the three statistics we can then distinguish the statistical correlations that determine the dilute thermodynamic behavior from the collective effects responsible for condensation.

We have also shown that Polychronakos statistics is thermodynamically equivalent to Bose or Fermi statistics up to a rescaling of the internal energy and an additive entropy contribution $N\ln|\alpha|$. This contribution modifies the entropy and the chemical potential without affecting the Hessian of the fundamental equation. As a consequence, systems that are thermodynamically different can have identical Ruppeiner geometries. The GTD metrics, on the other hand, distinguish these systems, because they contain information about the fundamental equation and its first derivatives in addition to its Hessian.

This difference becomes particularly relevant near condensation. While the Ruppeiner curvature has the same critical exponent for Bose and Polychronakos gases, the curvatures of $g^I$ and $g^{II}$ distinguish their critical behavior. For the Bose gas these curvatures diverge as $(T-T_c)^{-1}$, whereas for Polychronakos gases with $-1<\alpha<0$ they generally diverge as $(T-T_c)^{-2}$. The exceptional case in which the entropy vanishes precisely at condensation requires a separate analysis. Physically, the difference in the critical exponents can be understood from the chemical potential, which vanishes at condensation for the Bose gas but remains nonzero for the corresponding Polychronakos gases. This shows the importance of the chemical potential for the geometric critical behavior of quantum statistical systems, and it suggests that GTD can distinguish physical properties of condensation that are not reflected in the Ruppeiner geometry.

We also found that $g^I$ and $g^{II}$ have additional curvature singularities in Polychronakos statistics where the entropy vanishes. Although these singularities are not associated with the divergence of conventional thermodynamic response functions, they separate regions of positive and negative entropy. This suggests a possible relationship between the curvature singularities of the equilibrium space and the thermodynamic acceptability of the statistical model. In order to establish this relationship further investigation is needed, particularly regarding the microscopic interpretation of the entropy in generalized quantum statistics.

The results obtained in this work indicate that the geometric description of quantum statistical systems provides information not only about their condensation properties but also about the physical differences between their statistical distributions. There are several natural extensions of the present work. For example, one could investigate inclusion statistics \cite{OuvryPolychronakos2023,Ardabili2026}, for which condensation occurs even in two spatial dimensions, the equilibrium manifold $(U,V)$, or quantum gases in external traps. It would be particularly interesting to establish whether there is a general relationship between the chemical potential, the critical behavior of thermodynamic response functions, and the critical exponents of the GTD curvatures.

\section*{Acknowledgments}

SZ acknowledges support from SECIHTI grant Estancias Posdoctorales por M\'exico.
AI acknowledges financial support from SECIHTI-Mexico through the National Postgraduate
Scholarship Program (CVU 2222058). This work was supported by
UNAM-DGAPA-PAPIIT, grant No. 108225 and Conahcyt, grant No. CBF-2025-I-243.

\appendix

\section{Second derivatives and singularity conditions}
\label{app:hessian}

Here we collect the derivatives of $S(U,N)$ used in Sec.~\ref{sec:gtd}. Since $U$ and $S$ are given as functions of $(t,N)$ by Eq.~\eqref{eq:param}, the chain rule reads
\be
\partial_U\big|_N=\frac{1}{N^{\beta_U}\Phi'}\,\partial_t,\qquad
\partial_N\big|_U=\partial_N\big|_t-\frac{\beta_U\Phi}{N\Phi'}\,\partial_t
\label{eq:chain}
\ee
where the prime denotes $d/dt$. This gives $S_U=N^{1-\beta_U}h$ and $S_N=\Psi-\beta_U\Phi h$ with $h\equiv\Psi'/\Phi'$, so that $\beta_UUS_U+NS_N=N\Psi=S$ holds identically.
This is the direct check of the Euler identity \eqref{eq:euler}. If we apply Eq.~\eqref{eq:chain} once more, we obtain the second derivatives
\begin{gather}
S_{UU}=\frac{N^{1-2\beta_U}h'}{\Phi'},\qquad
S_{UN}=-\frac{N^{-\beta_U}X}{\Phi'},\nonumber\\
S_{NN}=\frac{\beta_U\Phi X}{N\Phi'},\qquad
X\equiv\beta_U\Phi h'+(\beta_U-1)\Psi'.
\label{eq:hessian}
\end{gather}
In the chart $t=\beta\mu$, Eq.~\eqref{eq:Aprime} gives $h=(d/2)y^{2/d}$, $\Phi h'=A$ and $X=1$.
If we insert Eq.~\eqref{eq:hessian} in Eq.~\eqref{eq:Ddef} and use $\Phi'^2=y^{-4/d}(1-\beta_UA)^2$ we find
\begin{gather}
D_I=\frac{\beta_UA-1}{N^{2\beta_U}\Phi'^2},\qquad D_{II}=\frac{\beta_UA}{N^{2\beta_U}\Phi'^2},\nonumber\\
D_{II}-D_I=S_{UN}^2=\frac{1}{N^{2\beta_U}\Phi'^2},
\end{gather}
which give $D_I$ and $D_{II}$ in Eq.~\eqref{eq:Dclosed}. For $D_{III}$ we use $x_U=\beta_UU/T=(d/2)\beta_U\,rN$, $x_N=-N\beta\mu$, and $\Sigma=N\Psi$. Then $x_Ux_ND_{II}-\frac14\Sigma^2(D_{II}-D_I)$ becomes Eq.~\eqref{eq:Dclosed}, with $B$ given by Eq.~\eqref{eq:B}, since $(d/2)\beta_U^2=(1+d/2)\beta_U$. The mixed derivative in Eq.~\eqref{eq:hessian}, with $X=1$ and $\Phi'=y^{-2/d}(1-\beta_UA)$, gives Eq.~\eqref{eq:SUN}, and Eq.~\eqref{eq:D3id} follows from Eq.~\eqref{eq:Ddef} with $D_{II}=D_I+S_{UN}^2$.

For completeness, let us now describe the zeros of $D_{III}$ at which $D_I\neq0$, which are excluded by the compatibility condition of Sec.~\ref{subsec:metrics}. They are the solutions of $B=0$, i.e.\ of $\Sigma^2=4\beta_UA\,x_Ux_N$, and exist only for $\beta\mu<0$. For the classical gas $A=r=1$ and $\Psi=1+d/2-\beta\mu$, and $B=0$ reduces to the quadratic equation
\be
\Big(1+\frac d2-\beta\mu\Big)^2+\frac{2(d+2)^2}{d}\,\beta\mu=0,
\ee
whose roots are
\be
-\beta\mu_\pm=\frac{(d+2)\big[(d+4)\pm2\sqrt{2(d+2)}\big]}{2d},
\label{eq:roots}
\ee
i.e.\ $-\beta\mu_\pm=6\pm4\sqrt2$ for $d=2$ and $\frac56(7\pm2\sqrt{10})$ for $d=3$. These are the double poles of $\mathcal{R}^{III}$ in Eq.~\eqref{eq:classical}. The upper root lies deep in the classical regime, at $n\lambda_T^d=8.7\times10^{-6}$ ($d=2$) and $1.5\times10^{-5}$ ($d=3$) for all statistics, while quantum statistics shifts the lower root into the degenerate region. For example, it lies at $n\lambda_T^2=0.919$ for Haldane--Wu statistics with $\kappa=1/4$, at $q=3.03$ for Gentile statistics at $n\lambda_T^2=1$, and at $n\lambda_T^3=0.614$ for Polychronakos statistics with $\alpha=-0.2$. These poles can be seen in Figs.~\ref{fig:hw2d}(a), \ref{fig:gentile}(a), and \ref{fig:poly}(b), respectively.

\section{Derivation of Eq.~(\ref{eq:Rcompact}) and explicit form of the curvatures}
\label{app:rup}

If we insert Eq.~\eqref{eq:hessian} into the curvature of $g^R=-\mathrm{Hess}\,S$ and use $\Phi'\Psi''-\Phi''\Psi'=\Phi'^2h'$, we find for arbitrary $\beta_U$
\be
N\Rup=\frac{\beta_U}{2}\,\frac{\Phi'\Psi'h'+\Phi\big(\Psi'h''-\Psi''h'\big)}{X\,\Psi'^2}.
\label{eq:Rmid}
\ee
In the chart $t=\beta\mu$ we have $X=1$ and $\Phi h'=A$, so $\Psi'=(1-\beta_UA)/(\beta_U-1)$ and $\Psi''=-\beta_UA'/(\beta_U-1)$. With $A'=\Phi'h'+\Phi h''$ and $\Phi'=\Psi'/h$, the numerator of Eq.~\eqref{eq:Rmid} becomes
\be
\frac{\Psi'^2h'}{h}+\Big(\Psi'A'-\frac{\Psi'^2h'}{h}\Big)+\frac{\beta_UAA'}{\beta_U-1}=\frac{A'}{\beta_U-1},
\ee
and with $\beta_U/[2(\beta_U-1)]=(d+2)/4$ Eq.~\eqref{eq:Rcompact} follows.

For the dilute limit we write $f_\nu=z-2^{d/2+1-\nu}A_2z^2+O(z^3)$, which defines $A_2$ through $\ln\Xi=(V/\lambda_T^d)(z-A_2z^2+\dots)$. Then $A=1-A_2z+O(z^2)$, $A'=z\,dA/dz=-A_2z+O(z^2)$ and $1-\beta_UA=-2/d+O(z)$, so Eq.~\eqref{eq:Rcompact} gives $N\Rup=-\frac{d+2}{4}A_2z+O(z^2)$; with $n\lambda_T^d=z+O(z^2)$ this is Eq.~\eqref{eq:virial}.

The curvatures of the GTD metrics follow in the same way. With $t=\beta\mu$, $\nu=\ln N$ and $\delta\equiv\beta_UA-1$, Eq.~\eqref{eq:hessian} gives
\be
\begin{aligned}
S_{UU}\,dU^2&=-N\frac{A\delta}{r}\Big(dt-\frac{\beta_Ur}{\delta}\,d\nu\Big)^2,\\
S_{UN}\,dU\,dN&=-N\Big(dt-\frac{\beta_Ur}{\delta}\,d\nu\Big)d\nu,\\
S_{NN}\,dN^2&=-N\frac{\beta_Ur}{\delta}\,d\nu^2 .
\end{aligned}
\label{eq:tnu}
\ee
Each of the four metrics therefore has the form $g=N^k(E\,dt^2+2F\,dt\,d\nu+G\,d\nu^2)$, with $k=1$ for $g^R$, $k=2$ for the GTD metrics, and coefficients that depend on $t$ only,
\be
\begin{aligned}
g^R:\quad&(E,F,G)=\Big(\frac{A\delta}{r},\,-\delta,\,\beta_Ur\Big),\\
g^I:\quad&(E,F,G)=-\Psi\Big(\frac{A\delta}{r},\,-\delta,\,\beta_Ur\Big),\\
g^{II}:\quad&(E,F,G)=\Psi\Big(\frac{A\delta}{r},\,-\beta_UA,\,\beta_Ur\Big),\\
g^{III}:\quad&(E,F,G)=\Big(-bA\delta,\,b\beta_UAr-\frac{\Psi}{2},\,-b\beta_Ur^2\Big),
\end{aligned}
\label{eq:EFG}
\ee
where $b=1+d/2$. For such a metric
\be
N^k\mathcal{R}=\frac{W\,(kF-G')'-\frac12W'\,(kF-G')}{W^2},
\label{eq:Rgeneral}
\ee
with $W=EG-F^2$, and the derivatives follow from $r'=1-A$ and $\Psi'=-\frac d2\delta$. For $g^R$ one has $W=\delta$ and $F-G'=-2/d$, which gives Eq.~\eqref{eq:Rcompact} again. In the GTD scalars the second derivative $A''$ cancels, so that all four curvatures depend on the thermodynamic state only through $\beta\mu$, $r$, $A$, and $A'$.
\section{Haldane--Wu statistics from state counting}
\label{app:hw}

Following Refs.~\cite{Haldane1991,Wu1994}, we group the single-particle states into cells $i$ containing $G_i\gg1$ states of energy $\varepsilon_i$, with $N_i$ particles in cell $i$. Haldane's generalized exclusion principle states that the number of states still available to a particle added to cell $i$ is
\be
d_i=G_i-\sum_jg_{ij}\,(N_j-\delta_{ij}),
\label{eq:haldane}
\ee
where $g_{ij}$ is the decrease of $d_i$ when one particle is added to cell $j$. Bosons have $g_{ij}=0$ and fermions $g_{ij}=\delta_{ij}$. For an ideal gas there is no mutual statistics between different cells, and $g_{ij}=\kappa\,\delta_{ij}$. The number of ways of placing $N_i$ identical particles in cell $i$ is then
\be
W_i=\frac{(d_i+N_i-1)!}{N_i!\,(d_i-1)!}=\frac{\big[G_i+(1-\kappa)(N_i-1)\big]!}{N_i!\,\big[G_i-\kappa N_i-(1-\kappa)\big]!}.
\ee
For $G_i,N_i\to\infty$ at fixed $n_i=N_i/G_i$, Stirling's formula gives
\begin{align}
\frac{\ln W_i}{G_i}\simeq{}&\big[1+(1-\kappa)n_i\big]\ln\big[1+(1-\kappa)n_i\big]\nonumber\\
&-n_i\ln n_i-(1-\kappa n_i)\ln(1-\kappa n_i).
\end{align}
The equilibrium occupation maximizes $\sum_i\big[\ln W_i-\beta(\varepsilon_i-\mu)N_i\big]$, which gives
\be
(1-\kappa)\ln\big[1+(1-\kappa)n_i\big]-\ln n_i+\kappa\ln(1-\kappa n_i)=\beta(\varepsilon_i-\mu).
\label{eq:hwmax}
\ee
Let us define $w_i\equiv(1-\kappa n_i)/n_i$, i.e., $n_i=1/(w_i+\kappa)$. Then $1+(1-\kappa)n_i=n_i(1+w_i)$ and $1-\kappa n_i=n_iw_i$, and Eq.~\eqref{eq:hwmax} becomes Wu's equation $w_i^\kappa(1+w_i)^{1-\kappa}=e^{\beta(\varepsilon_i-\mu)}$, i.e., Eq.~\eqref{eq:wu}.   In this step we can check the limits for bosons ($\kappa=0$) and fermions ($\kappa=1$). If $\kappa=0$ we recover $\bar n=1/(e^{\beta(\varepsilon-\mu)}-1)$, which is the Bose--Einstein distribution, and for $\kappa=1$ we recover the Fermi--Dirac distribution $\bar n=1/(e^{\beta(\varepsilon-\mu)}+1)$.   If we insert the solution back, we find $\ln\Xi=\sum_iG_i\ln[(1+w_i)/w_i]$.

In the continuum limit $\sum_iG_i\to\int d\varepsilon\,D(\varepsilon)$, with $D(\varepsilon)=(V/\lambda_T^d)\,\beta^{d/2}\varepsilon^{d/2-1}/\Gamma(d/2)$ for spinless particles. With $\eta=\beta\varepsilon$ and $d\ln[(1+w)/w]/d\eta=-\bar n$, an integration by parts gives $\ln\Xi=(V/\lambda_T^d)f_{d/2+1}$ and $N=(V/\lambda_T^d)f_{d/2}$, with $f_\nu$ as in Eq.~\eqref{eq:fnu}.

In $d=2$ all integrals are elementary in $w$. Differentiating Wu's equation gives $d\eta=(w+\kappa)\,dw/[w(1+w)]$, so that $\bar n\,d\eta=dw/[w(1+w)]$ and
\be
n\lambda_T^2=f_1=\int_{w_0}^\infty\frac{dw}{w(1+w)}=\ln\frac{1+w_0}{w_0},
\ee
where $w_0$ is the value of $w$ at $\varepsilon=0$. In the same way, with $\eta(w)=\kappa\ln(w/w_0)+(1-\kappa)\ln[(1+w)/(1+w_0)]$,
\be
f_2=\int_{w_0}^\infty\frac{\eta(w)\,dw}{w(1+w)}=\Li_2\big(1-e^{-y}\big)+\frac\kappa2\,y^2 .
\ee
At $\varepsilon=0$ Wu's equation gives $\beta\mu=\kappa y-L(y)$. Since $U=PV=T\ln\Xi$ in two dimensions, these results together with Eq.~\eqref{eq:thermo} give Eq.~\eqref{eq:hw2d}.

\section{Gentile statistics}
\label{app:gentile}

In Gentile statistics each single-particle level of energy $\varepsilon$ can hold $j=0,1,\dots,q$ particles, all with weight one. Its contribution to the grand partition function is the finite geometric sum
\be
\Xi_\varepsilon=\sum_{j=0}^{q}u^j=\frac{1-u^{q+1}}{1-u},\qquad u=ze^{-\beta\varepsilon},
\label{eq:gentileXi}
\ee
and $\ln\Xi=\sum_\varepsilon\ln\Xi_\varepsilon$. The mean occupation $\bar n=u\,\partial_u\ln\Xi_\varepsilon$ is Eq.~\eqref{eq:gentile}, and in powers of $u$
\be
\bar n=\sum_{k\ge1}\Big[u^k-(q+1)\,u^{(q+1)k}\Big].
\label{eq:gentileseries}
\ee
If we insert Eq.~\eqref{eq:gentileseries} in Eq.~\eqref{eq:fnu} and integrate term by term, we obtain $f_\nu=\Li_\nu(z)-(q+1)^{1-\nu}\Li_\nu(z^{q+1})$, first for $z<1$ and then, by analytic continuation, for all $z>0$. Since the sum \eqref{eq:gentileXi} is finite for every $u$, the fugacity is not restricted to $z<1$, unlike in the Bose case. The occupation of the lowest level,
\be
\bar n(0)=\frac{z}{1-z}-\frac{(q+1)\,z^{q+1}}{1-z^{q+1}},
\ee
grows smoothly from $0$ to $q$ as $z$ goes from $0$ to $\infty$, and equals $q/2$ at $z=1$. In the thermodynamic limit it adds a term of order one to $N=(V/\lambda_T^d)f_{d/2}(z)$, which is of order $V$, so that for finite $q$ the ground state is never macroscopically occupied. This is the reason why the temperature $T_q$ of Eq.~\eqref{eq:Tq} does not mark a phase transition \cite{DaiXie2004}.

\section{Curvature of $g^I$ at condensation for $\alpha$-statistics}
\label{app:poly}

Here we show why $\mathcal{R}^I$ diverges as $w_0^{-1}$ at the condensation of a Polychronakos gas.
Written out, Eq.~\eqref{eq:conformal} reads $\mathcal{R}^I=-\Rup/S+\Delta_RS/S^2-|\nabla S|_R^2/S^3$, and the Laplacian term dominates. In the chart $\theta^a=(\beta,\beta\mu)$, in which $g^R$ is the Hessian of $\ln\Xi$, one has $\nabla S=-\theta$ and
\be
\Delta_RS=-2-\tfrac12\,\theta^a\partial_a\ln\det g^R ,
\ee
with $\det g^R\propto A\propto w_0^{-1/2}$ near condensation. For the Bose gas $\beta\mu\simeq-w_0\to0$ and $\Delta_RS\to d/2-3/4$ stays finite; for $\alpha$-statistics $\beta\mu\to-\ln|\alpha|\neq0$, so that $\Delta_RS\simeq\ln|\alpha|/(4w_0)$.
These limits follow from the explicit form of the Laplacian. In the chart $(\beta,\beta\mu)$ one has $\ln\Xi\propto\beta^{-d/2}f_{d/2+1}(\beta\mu)$, so that
\be
\det g^R\propto\beta^{-d-2}f_{d/2}^2\,(\beta_UA-1),
\ee
and therefore
\be
\Delta_RS=\frac d2-1-\frac{\beta\mu}{2}\left[\frac{2f_{d/2-1}}{f_{d/2}}+\frac{\beta_UA'}{\beta_UA-1}\right].
\ee
Near condensation $A\simeq c\,w_0^{-1/2}$, so that $A'/A\simeq1/(2w_0)$, while the first term in the bracket grows only as $w_0^{-1/2}$. For the Bose gas the prefactor $\beta\mu\simeq-w_0$ makes the bracket term finite, whereas for $\alpha$-statistics $\beta\mu\to-\ln|\alpha|$ and $\Delta_RS\simeq\ln|\alpha|/(4w_0)$. Inserting this in Eq.~\eqref{eq:conformal}, with $S\simeq N\Psi_\alpha$, gives Eq.~\eqref{eq:polyRI}.
The gradient term contributes only at order $w_0^{-1/2}$: $|\nabla S|_R^2/N=g_R^{ab}S_aS_b/N$ stays finite for the Bose gas ($1.93$ at $w_0=10^{-6}$), and for $\alpha$-statistics, where $S_N\to\ln|\alpha|$, it grows as $w_0^{-1/2}$ ($326$ at $w_0=10^{-6}$ and $1031$ at $10^{-7}$ for $\alpha=-0.5$).

\bibliography{0refs_v1}

@article{Gentile1940,
  author={Gentile, Giovanni}, title={Osservazioni sopra le statistiche intermedie},
  journal={Il Nuovo Cimento}, volume={17}, pages={493--497}, year={1940},
  doi={10.1007/BF02960187}
}

@article{Gentile1942,
  author={Gentile, Giovanni}, title={Le statistiche intermedie e le propriet{\`a} dell'elio liquido},
  journal={Il Nuovo Cimento}, volume={19}, pages={109--125}, year={1942},
  doi={10.1007/BF02960192}
}

@article{Haldane1991,
  author={Haldane, F. D. M.}, title={{``Fractional statistics'' in arbitrary dimensions: A generalization of the Pauli principle}},
  journal={Physical Review Letters}, volume={67}, pages={937--940}, year={1991},
  doi={10.1103/PhysRevLett.67.937}
}

@article{Wu1994,
  author={Wu, Yong-Shi}, title={Statistical distribution for generalized ideal gas of fractional-statistics particles},
  journal={Physical Review Letters}, volume={73}, pages={922--925}, year={1994},
  doi={10.1103/PhysRevLett.73.922}
}

@article{Isakov1994,
  author={Isakov, S. B.}, title={Statistical mechanics for a class of quantum statistics},
  journal={Physical Review Letters}, volume={73}, pages={2150--2153}, year={1994},
  doi={10.1103/PhysRevLett.73.2150}
}

@article{NayakWilczek1994,
  author={Nayak, Chetan and Wilczek, Frank},
  title={Exclusion statistics: Low-temperature properties, fluctuations, duality, and applications},
  journal={Physical Review Letters}, volume={73}, pages={2740--2743}, year={1994},
  doi={10.1103/PhysRevLett.73.2740}
}

@article{MurthyShankar1994,
  author={Murthy, M. V. N. and Shankar, R.}, title={Haldane exclusion statistics and second virial coefficient},
  journal={Physical Review Letters}, volume={72}, pages={3629--3633}, year={1994},
  doi={10.1103/PhysRevLett.72.3629}
}

@article{DasnieresOuvry1994,
  author={Dasni{\`e}res de Veigy, Alain and Ouvry, St{\'e}phane},
  title={Equation of state of an anyon gas in a strong magnetic field},
  journal={Physical Review Letters}, volume={72}, pages={600--603}, year={1994},
  doi={10.1103/PhysRevLett.72.600}
}

@article{AringazinMazhitov2002,
  author={Aringazin, A. K. and Mazhitov, M. I.},
  title={Combinatorial interpretation of {Haldane-Wu} fractional exclusion statistics},
  journal={Physical Review E}, volume={66}, pages={026116}, year={2002},
  doi={10.1103/PhysRevE.66.026116}
}

@article{Polychronakos1996,
  author={Polychronakos, Alexios P.}, title={Probabilities and path-integral realization of exclusion statistics},
  journal={Physics Letters B}, volume={365}, pages={202--206}, year={1996},
  doi={10.1016/0370-2693(95)01302-4}, eprint={hep-th/9503077}, archivePrefix={arXiv}
}

@article{OuvryPolychronakos2023,
  author={Ouvry, St{\'e}phane and Polychronakos, Alexios P.},
  title={Inclusion statistics and particle condensation in two dimensions},
  journal={Physical Review E}, volume={107}, pages={L062102}, year={2023},
  doi={10.1103/PhysRevE.107.L062102}
}

@article{LeinaasMyrheim1977,
  author={Leinaas, J. M. and Myrheim, J.}, title={On the theory of identical particles},
  journal={Il Nuovo Cimento B}, volume={37}, pages={1--23}, year={1977},
  doi={10.1007/BF02727953}
}

@article{Wilczek1982,
  author={Wilczek, Frank}, title={Quantum mechanics of fractional-spin particles},
  journal={Physical Review Letters}, volume={49}, pages={957--959}, year={1982},
  doi={10.1103/PhysRevLett.49.957}
}

@article{Arovas1985,
  author={Arovas, Daniel P. and Schrieffer, J. R. and Wilczek, Frank and Zee, A.},
  title={Statistical mechanics of anyons},
  journal={Nuclear Physics B}, volume={251}, pages={117--126}, year={1985},
  doi={10.1016/0550-3213(85)90252-4}
}

@book{Khare2005,
  author={Khare, Avinash}, title={Fractional Statistics and Quantum Theory}, edition={2nd},
  publisher={World Scientific}, address={Singapore}, year={2005}, doi={10.1142/5752}
}

@article{May1964,
  author={May, Robert M.}, title={Quantum statistics of ideal gases in two dimensions},
  journal={Physical Review}, volume={135}, pages={A1515--A1518}, year={1964},
  doi={10.1103/PhysRev.135.A1515}
}

@article{Weinhold1975,
  author={Weinhold, Frank}, title={Metric geometry of equilibrium thermodynamics},
  journal={The Journal of Chemical Physics}, volume={63}, pages={2479--2483}, year={1975},
  doi={10.1063/1.431689}
}

@article{Ruppeiner1979,
  author={Ruppeiner, George}, title={Thermodynamics: A {Riemannian} geometric model},
  journal={Physical Review A}, volume={20}, pages={1608--1613}, year={1979},
  doi={10.1103/PhysRevA.20.1608}
}

@article{Ruppeiner1995,
  author={Ruppeiner, George}, title={Riemannian geometry in thermodynamic fluctuation theory},
  journal={Reviews of Modern Physics}, volume={67}, pages={605--659}, year={1995},
  doi={10.1103/RevModPhys.67.605}, note={Erratum: Rev. Mod. Phys. 68, 313 (1996)}
}

@article{Ruppeiner2010,
  author={Ruppeiner, George}, title={Thermodynamic curvature measures interactions},
  journal={American Journal of Physics}, volume={78}, pages={1170--1180}, year={2010},
  doi={10.1119/1.3459936}
}

@article{JanyszekMrugala1990,
  author={Janyszek, H. and Mruga{\l}a, R.}, title={Riemannian geometry and stability of ideal quantum gases},
  journal={Journal of Physics A: Mathematical and General}, volume={23}, pages={467--476}, year={1990},
  doi={10.1088/0305-4470/23/4/016}
}

@article{Oshima1999,
  author={Oshima, Hiroshi and Obata, Tsunehiro and Hara, Hiroaki},
  title={Riemann scalar curvature of ideal quantum gases obeying {Gentile's} statistics},
  journal={Journal of Physics A: Mathematical and General}, volume={32}, pages={6373--6383}, year={1999},
  doi={10.1088/0305-4470/32/36/302}
}

@article{Mirza2008,
  author={Mirza, Behrouz and Mohammadzadeh, Hosein}, title={Ruppeiner geometry of anyon gas},
  journal={Physical Review E}, volume={78}, pages={021127}, year={2008},
  doi={10.1103/PhysRevE.78.021127}, eprint={0808.0241}, archivePrefix={arXiv}
}

@article{Mirza2009,
  author={Mirza, Behrouz and Mohammadzadeh, Hosein}, title={Nonperturbative thermodynamic geometry of anyon gas},
  journal={Physical Review E}, volume={80}, pages={011132}, year={2009},
  doi={10.1103/PhysRevE.80.011132}, eprint={0907.3899}, archivePrefix={arXiv}
}

@article{Mirza2010,
  author={Mirza, Behrouz and Mohammadzadeh, Hosein}, title={Thermodynamic geometry of fractional statistics},
  journal={Physical Review E}, volume={82}, pages={031137}, year={2010},
  doi={10.1103/PhysRevE.82.031137}, eprint={1009.4301}, archivePrefix={arXiv}
}

@article{Ardabili2026,
  author={Esmaili, Habib and Naghizadeh Ardabili, M. H. and Yahyayi Monem, Omid and Ebadi, Zahra and Mohammadzadeh, Hosein},
  title={Thermodynamic geometry of inclusion statistics},
  journal={arXiv e-prints}, year={2026}, eprint={2609.13787}, archivePrefix={arXiv}
}

@article{Quevedo2007,
  author={Quevedo, Hernando}, title={Geometrothermodynamics},
  journal={Journal of Mathematical Physics}, volume={48}, pages={013506}, year={2007},
  doi={10.1063/1.2409524}, eprint={physics/0604164}, archivePrefix={arXiv}
}

@article{QuevedoQuevedoSanchez2017,
  author={Quevedo, Hernando and Quevedo, Mar{\'i}a N. and S{\'a}nchez, Alberto},
  title={Homogeneity and thermodynamic identities in geometrothermodynamics},
  journal={The European Physical Journal C}, volume={77}, pages={158}, year={2017},
  doi={10.1140/epjc/s10052-017-4739-3}, eprint={1701.06702}, archivePrefix={arXiv}
}

@article{QuevedoQuevedoSanchez2019,
  author={Quevedo, Hernando and Quevedo, Mar{\'i}a N. and S{\'a}nchez, Alberto},
  title={Quasi-homogeneous black hole thermodynamics},
  journal={The European Physical Journal C}, volume={79}, pages={229}, year={2019},
  doi={10.1140/epjc/s10052-019-6745-0}
}

@article{ZaldivarQuevedo2023,
  author={Zaldivar, Sasha A. and Quevedo, Hernando},
  title={Ideal quantum gases: A geometrothermodynamic approach},
  journal={Journal of Geometry and Physics}, volume={189}, pages={104837}, year={2023},
  doi={10.1016/j.geomphys.2023.104837}, eprint={1512.08755}, archivePrefix={arXiv}
}

@article{DaiXie2004,
  author={Dai, Wu-Sheng and Xie, Mi}, title={Gentile statistics with a large maximum occupation number},
  journal={Annals of Physics}, volume={309}, pages={295--305}, year={2004},
  doi={10.1016/j.aop.2003.08.018}, eprint={cond-mat/0310066}, archivePrefix={arXiv}
}

@article{DaiXie2009,
  author={Dai, Wu-Sheng and Xie, Mi}, title={Do bosons obey {Bose-Einstein} distribution: Two iterated limits of {Gentile} distribution},
  journal={Physics Letters A}, volume={373}, pages={1524--1526}, year={2009},
  doi={10.1016/j.physleta.2009.02.054}, eprint={0906.3777}, archivePrefix={arXiv}
}

@article{Chaturvedi1997,
  author={Chaturvedi, S. and Srinivasan, V.}, title={Interpolations between {Bose} and {Fermi} statistics},
  journal={Physica A: Statistical Mechanics and its Applications}, volume={246}, pages={576--586}, year={1997},
  doi={10.1016/S0378-4371(97)00348-8}
}

@article{QuevedoQuevedoSanchez2022,
  author={Quevedo, Hernando and Quevedo, Mar{\'i}a N. and S{\'a}nchez, Alberto},
  title={Geometrothermodynamics of van der {Waals} systems},
  journal={Journal of Geometry and Physics}, volume={176}, pages={104495}, year={2022},
  doi={10.1016/j.geomphys.2022.104495}, eprint={2110.02746}, archivePrefix={arXiv}
}

@article{Hohenberg1967,
  author={Hohenberg, P. C.}, title={Existence of long-range order in one and two dimensions},
  journal={Physical Review}, volume={158}, pages={383--386}, year={1967},
  doi={10.1103/PhysRev.158.383}
}

@article{PessoaCafaro2021,
  author={Pessoa, Pedro and Cafaro, Carlo},
  title={Information geometry for {Fermi--Dirac} and {Bose--Einstein} quantum statistics},
  journal={Physica A: Statistical Mechanics and its Applications}, volume={576}, pages={126061}, year={2021},
  doi={10.1016/j.physa.2021.126061}, eprint={2103.00935}, archivePrefix={arXiv}
}

@article{Pessoa2023,
  author={Pessoa, Pedro},
  title={Information geometry and {Bose--Einstein} condensation},
  journal={Chaos}, volume={33}, pages={033101}, year={2023},
  doi={10.1063/5.0136244}, eprint={2302.03182}, archivePrefix={arXiv}
}

@article{Quevedo2008,
  author={Quevedo, Hernando}, title={Geometrothermodynamics of black holes},
  journal={General Relativity and Gravitation}, volume={40}, pages={971--984}, year={2008},
  doi={10.1007/s10714-007-0586-0}
}

@article{Alvarez2008,
  author={{\'A}lvarez, Jos{\'e} L. and Quevedo, Hernando and S{\'a}nchez, Alberto},
  title={Unified geometric description of black hole thermodynamics},
  journal={Physical Review D}, volume={77}, pages={084004}, year={2008},
  doi={10.1103/PhysRevD.77.084004}, eprint={0801.2279}, archivePrefix={arXiv}
}

@article{QuevedoSanchez2008,
  author={Quevedo, Hernando and S{\'a}nchez, Alberto},
  title={Geometrothermodynamics of asymptotically anti-de {Sitter} black holes},
  journal={Journal of High Energy Physics}, volume={2008}, number={09}, pages={034}, year={2008},
  doi={10.1088/1126-6708/2008/09/034}
}

@article{VazquezQuevedoSanchez2010,
  author={V{\'a}zquez, Alejandro and Quevedo, Hernando and S{\'a}nchez, Alberto},
  title={Thermodynamic systems as extremal hypersurfaces},
  journal={Journal of Geometry and Physics}, volume={60}, pages={1942--1949}, year={2010},
  doi={10.1016/j.geomphys.2010.08.001}
}

@article{QuevedoSanchezTajVazquez2011,
  author={Quevedo, Hernando and S{\'a}nchez, Alberto and Taj, Safia and V{\'a}zquez, Alejandro},
  title={Phase transitions in geometrothermodynamics},
  journal={General Relativity and Gravitation}, volume={43}, pages={1153--1165}, year={2011},
  doi={10.1007/s10714-010-0996-2}
}

@article{Bravetti2013,
  author={Bravetti, Alessandro and Lopez-Monsalvo, Cesar S. and Nettel, Francisco and Quevedo, Hernando},
  title={The conformal metric structure of geometrothermodynamics},
  journal={Journal of Mathematical Physics}, volume={54}, pages={033513}, year={2013},
  doi={10.1063/1.4795136}
}

@article{Bravetti2014,
  author={Bravetti, Alessandro and Lopez-Monsalvo, Cesar S. and Nettel, Francisco and Quevedo, Hernando},
  title={Representation invariant geometrothermodynamics: Applications to ordinary thermodynamic systems},
  journal={Journal of Geometry and Physics}, volume={81}, pages={1--9}, year={2014},
  doi={10.1016/j.geomphys.2014.03.001}
}

@article{PinedaReyes2019,
  author={Pineda-Reyes, V. and Escamilla-Herrera, L. F. and Gruber, C. and Nettel, F. and Quevedo, H.},
  title={Statistical origin of {Legendre} invariant metrics},
  journal={Physica A: Statistical Mechanics and its Applications}, volume={526}, pages={120767}, year={2019},
  doi={10.1016/j.physa.2019.04.003}
}

@article{Pineda2019,
  author={Pineda, Viridiana and Quevedo, Hernando and Quevedo, Mar{\'i}a N. and S{\'a}nchez, Alberto and Vald{\'e}s, Edgar},
  title={The physical significance of geometrothermodynamic metrics},
  journal={International Journal of Geometric Methods in Modern Physics}, volume={16}, pages={1950168}, year={2019},
  doi={10.1142/S0219887819501688}
}

@article{QuevedoQuevedo2023,
  author={Quevedo, Hernando and Quevedo, Mar{\'i}a N.},
  title={Unified representation of homogeneous and quasi-homogenous systems in geometrothermodynamics},
  journal={Physics Letters B}, volume={838}, pages={137678}, year={2023},
  doi={10.1016/j.physletb.2023.137678}
}

@article{Ladino2024,
  author={Ladino, Jose M. and Romero-Figueroa, Carlos E. and Quevedo, Hernando},
  title={Phase transitions, shadows, and microstructure of {Reissner-Nordstr{\"o}m}-anti-de-{Sitter} black holes from a geometrothermodynamic perspective},
  journal={Nuclear Physics B}, volume={1009}, pages={116734}, year={2024},
  doi={10.1016/j.nuclphysb.2024.116734}
}

@article{Ladino2025,
  author={Ladino, Jose Miguel and Romero-Figueroa, Carlos E. and Quevedo, Hernando},
  title={Phase transitions, shadows, and microstructure of {Kerr}-anti-de {Sitter} black holes from geometrothermodynamics},
  journal={Nuclear Physics B}, volume={1018}, pages={117031}, year={2025},
  doi={10.1016/j.nuclphysb.2025.117031}
}

@article{Ladino2026,
  author={Ladino, Jose Miguel and Romero-Figueroa, Carlos E. and Quevedo, Hernando},
  title={Probing black hole thermodynamics and microstructure via the shadow of {Sagittarius A*}},
  journal={The European Physical Journal C}, volume={86}, pages={748}, year={2026},
  doi={10.1140/epjc/s10052-026-16014-2}
}

@misc{LadinoIdrissov2026,
  author={Ladino, Jose Miguel and Idrissov, Anuar and Romero-Figueroa, Carlos E. and Quevedo, Hernando},
  title={Naked singularities and black hole thermodynamics from shadows and photon rings in the quantum {Oppenheimer-Snyder} model},
  year={2026}, eprint={2610.00640}, archivePrefix={arXiv}
}

@misc{IdrissovQuevedo2026,
  author={Idrissov, Anuar and Quevedo, Hernando},
  title={Geometrothermodynamics and thermodynamic topology of the {Kerr-Bertotti-Robinson} black hole},
  year={2026}, eprint={2612.08569}, archivePrefix={arXiv}
}

@article{QuevedoReview2026,
  author={Quevedo, Hernando and Ladino, Jose Miguel and Romero-Figueroa, Carlos E. and Zaldivar, Sasha A.},
  title={Geometrothermodynamics of black hole shadows: A review},
  journal={Entropy}, volume={28}, pages={1284}, year={2026},
  doi={10.3390/e28111284}, eprint={2610.10638}, archivePrefix={arXiv}
}

@article{Quevedo2026,
  author={Quevedo, Hernando},
  title={Quasi-homogeneous black hole geometrothermodynamics in {Einstein-Maxwell} theory},
  journal={International Journal of Modern Physics A}, volume={41}, pages={2646014}, year={2026},
  doi={10.1142/S0217751X26460140}, eprint={2605.06602}, archivePrefix={arXiv}
}

@article{QuevedoQuevedo2026,
  author={Quevedo, Hernando and Quevedo, Mar{\'i}a N.},
  title={Non-extensive and quasi-homogeneous geometrothermodynamics},
  journal={Nuclear Physics B}, volume={1023}, pages={117321}, year={2026},
  doi={10.1016/j.nuclphysb.2026.117321}, eprint={2506.21342}, archivePrefix={arXiv}
}

@article{Sekhmani2025,
  author={Sekhmani, Y. and Luciano, G. G. and Maurya, S. K. and Rayimbaev, J. and Jasim, M. K. and Ibragimov, I. and Muminov, S.},
  title={Topological signatures and geometrothermodynamics of critical phenomena in regularized {Maxwell} black holes},
  journal={Physics of the Dark Universe}, volume={50}, pages={102146}, year={2025},
  doi={10.1016/j.dark.2025.102146}, eprint={2510.20983}, archivePrefix={arXiv}
}

\end{document}